\documentclass[12pt]{iopart}

\usepackage{iopams}  
\usepackage{graphicx}
\usepackage{xcolor}
\usepackage{amssymb}

\newcommand{\bq}{\begin{equation}}
\newcommand{\eq}{\end{equation}}
\newcommand{\bqn}{\begin{eqnarray}}
\newcommand{\eqn}{\end{eqnarray}}
\newcommand{\nb}{\nonumber}
\newcommand{\lb}{\label}

\graphicspath{{Figuras/}}

\begin{document}

\title{Cylindrical Black Holes in Einstein-Aether Theory}

\author{R. Chan$^{1}$, M. F. A. da Silva$^{2}$ and V. H. Satheeshkumar$^{3}$} 

\address{
			$^{1}$Coordena\c{c}\~{a}o de Astronomia e Astrof\'{i}sica,
			Observat\'{o}rio Nacional (ON), Rio de Janeiro, RJ 20921-400, Brazil
			\\
			$^{2}$Departamento de F\'{i}sica Te\'{o}rica, 
			Universidade do Estado do Rio de Janeiro (UERJ), Rio de Janeiro, RJ 20550-900, Brazil
			\\
			$^{3}$Departamento de F\'{\i}sica, Universidade Federal do Estado do Rio de Janeiro (UNIRIO), Rio de Janeiro, RJ 22290-240, Brazil
			}
			
\ead{chan@on.br, mfasnic@gmail.com, vhsatheeshkumar@gmail.com}

\begin{abstract}
In this work, we obtain several exact solutions for a cylindrically symmetric static spacetime in the dynamical Einstein-Aether (EA) theory, where the aether vector has both temporal and radial components. We present two surprising new results: the existence of black holes and universal horizons in cylindrical symmetry, neither of which exists in General Relativity (GR) under cylindrical symmetry, unlike in the spherical case. In addition to this new result in the EA theory, we also found several new solutions in which up to four different aether vectors exist for the same metric. In this paper, $\Sigma$ depends on a combination of the aether parameters, i.e., $\Sigma=\Sigma(c_2,c_{13},c_{14})$. By analogy with the quantity $\sigma$, which represents the linear energy density in our previous paper, we are led to conclude that the energy density depends on the aether parameters, which is unexpected. Many of the metric solutions obtained in EA theory are generalizations of the Levi-Civita (LC) spacetime in GR theory.
\end{abstract}

\section{Introduction}

Cylindrical spacetimes are of great interest because they allow the study of a wide range of physical systems, from cosmic strings to topological defects, and let us test whether horizons form without spherical symmetry and whether collapse produces naked singularities. Cylindrical spacetimes admit two commuting spacelike Killing vectors and serve as mathematical laboratories for testing symmetry-related characteristics. The study of cylindrical symmetry in GR began with Tullio Levi-Civita \cite{101} in 1919, who found an exact, static, cylindrically symmetric vacuum solution to Einstein's field equations describing the gravitational field outside an infinite cylinder. The two striking features were that this solution had no event horizon or coordinate subtleties like those in the Schwarzschild solution found four years earlier and, secondly, that the infinite line mass is characterized not by a single linear mass density, as in Newtonian gravity, but by two independent parameters \cite{102,103,104,106}, one describing the Newtonian energy per unit length of the source and the other related to the angular defect. While the first parameter is interpreted as Newtonian mass per unit length for low matter densities, several difficulties arise at higher densities, allowing different interpretations \cite{102,104,507}. The second parameter has interpretations from global topology \cite{102,118,119} and produces a gravitational analog of the Aharonov-Bohm effect \cite{118,119,105,132,149, Muriano, LewisWeyl}. It has been shown \cite{160,170} that when the Levi-Civita (LC) metric is generalized to include the cosmological constant $ \Lambda $, its conformal properties are dramatically modified \cite{170,100,180,190,200,221,500}.

The stationary rotating extension of the LC spacetime was discovered independently by Lanczos \cite{Lanczos:1924zz} in 1924 and Lewis in 1932 \cite {31}. In its usual parameterization, it has four parameters, which reduce to three essential ones, and connects to the Weyl class via coordinate transformations.  Furthermore, it has been shown that rotation gives rise to two families of spacetimes, one with a flat Minkowski spacetime limit and the other without \cite{33,34,35,36}. Later, Krasinski \cite{Krasinski} and Santos \cite{Santos} introduced a cosmological constant in these spacetimes. These spacetimes have been extensively studied, often yielding unusual results that still require interpretation, such as the relationship between the LC, Gamma, and Schwarzschild metrics \cite{Herrera1, Herrera2}. That is, century-old problems in GR remain that need attention.

The field equations for the time-dependent vacuum with cylindrical symmetry were obtained by Einstein and Rosen \cite{Einstein}. They described the exterior spacetime of a collapsing cylindrical source \cite{229,217}, which produces gravitational waves. In fact, cylindrical symmetry is the simplest symmetry capable of producing gravitational waves.

In this article, we investigate cylindrical symmetry in EA theory, which considers the existence of a vector field that defines a preferred frame in spacetime \cite{JacobsonMattingly2001}, \cite{Jacobson2009} and breaks Lorentz's local symmetry while maintaining general covariance and the second-order field equations. This has been a well-studied alternative theory of gravity and a candidate for quantizing gravity, see for example, in the field of cosmology \cite{CarrollLim2004}, \cite{CampistaEtAl}, \cite{ChanEtAlFried} and in the study of gravitational collapse \cite{ElingJacobson2006}, \cite{CroppLiberatiMohdVisser2014}, \cite{DingWangWang2015},  \cite{BarausseSotiriouVega2016}, \cite{DingWangWangZhu2016}, \cite{ZhuWuJamilJusufi2019}, \cite{ChanEtAlSchw} gravitational waves  \cite{Abbott2016} \cite{Oost2018}\cite{Zhang2020}, high energy jets in galaxies \cite{Gariel2017}, \cite{500}, \cite{Steadman}, \cite{Opher}. Given how different the physical and geometric properties of cylindrical spacetimes in GR are from those of Newtonian gravity, it is worth searching for cylindrically symmetric solutions starting with the static vacuum solution, similar to the LC solution in EA.

We present several solutions for the static, cylindrically symmetric vacuum in EA theory and explore some of their properties. We show that a generalization of the LC spacetime exists  and that the aether field changes some geometric aspects, as it appears explicitly in the metric. The paper is organized as follows.  In Section 2, we present the field equations in EA for a cylindrically symmetric, static spacetime. In Section 3, we briefly comment on the implications of cylindrical symmetry for black hole thermodynamics. In Sections 4 to 8, we present and analyze the solutions, covering both general and special cases. Finally, in Section 8, we discuss our results.

\section{Field Equations in the EA theory}

The general action of the EA theory, in a background where the  metric signature is $({-}{+}{+}{+})$ and the units are chosen so that the speed of light defined by the metric $g_{ab}$ is unity, is given by 
\bq 
S =  \frac{1}{16\pi G}\int \sqrt{-g}~(R+L_{\rm aether}+L_{\rm matter}) d^{4}x,
\label{action}
\eq
where, the first term defined by $R$ is the usual Ricci scalar, and $G$ the EA coupling constant.
The second term, the aether Lagrangian, is given by
\bq 
L_{\rm aether} =  \frac{1}{16\pi G} [-K^{ab}{}_{mn} \nabla_a u^m
\nabla_b u^n +
\lambda(g_{ab}u^a u^b + 1)],
\lb{LEAG}
\eq
where the tensor ${K^{ab}}_{mn}$ is defined as
\bq {{K^{ab}}_{mn}} = c_1 g^{ab}g_{mn}+c_2\delta^{a}_{m} \delta^{b}_{n}
+c_3\delta^{a}_{n}\delta^{b}_{m}-c_4u^a u^b g_{mn},
\lb{Kab}
\eq
being the $c_i$ dimensionless coupling constants, and $\lambda$
a Lagrange multiplier enforcing the unit timelike constraint on the aether, and 
\bq
\delta^a_m \delta^b_n =g^{a\alpha}g_{\alpha m} g^{b\beta}g_{\beta n}.
\eq

Finally, the last term, $L_{\rm matter}$, is the matter Lagrangian, which depends on the metric tensor and the matter field.

In the weak-field, slow-motion limit, EA theory reduces to Newtonian gravity with a value of  Newton's constant $G_{\rm N}$ related to the parameter $G$ in the action (\ref{action})  by  { \cite{Garfinkle2007}},
\bq
G = G_N\left(1-\frac{c_1+c_4}{2}\right).
\lb{Ge}
\eq

Note that if $c_1=-c_4$, the EA coupling constant $G$ becomes the Newtonian coupling constant $G_N$, without {necessarily} imposing $c_1=c_4=0$.

The field equations are obtained by extremizing the action with respect to the independent variables of the system. The variation with respect to the Lagrange multiplier $\lambda$ imposes the condition that $u^a$ is a unit timelike vector, thus 
\bq
g_{ab}u^a u^b = -1,
\lb{LagMul}
\eq
while the variation of the action with respect $u^a$, leads to \cite{Garfinkle2007}
\bq
\nabla_a J^a_b + c_4 a_a \nabla_b u^a + \lambda u_b = 0,
\eq
where,
\bq
J^a_m=K^{ab}_{mn} \nabla_b u^n,
\eq
and
\bq
a_a=u^b \nabla_b u_a.
\lb{aa}
\eq
The variation of the action with respect to the metric $g_{mn}$ gives the dynamical equations,
\bq
G^{Einstein}_{ab} = T^{aether}_{ab} +8 \pi G  T^{matter}_{ab},
\lb{EA}
\eq
where 
\bqn
G^{Einstein}_{ab} &=& R_{ab} - \frac{1}{2} g_{ab} R, \nb \\
T^{aether}_{ab}&=& \nabla_c [ J^c\;_{(a} u_{b)} + u^c J_{(ab)} - J_{(a} \;^c u_{b)}] - \frac{1}{2} g_{ab} J^c_d \nabla_c u^d+ \lambda u_a u_b  \nb \\
& & + c_1 [\nabla_a u_c \nabla_b u^c - \nabla^c u_a \nabla_c u_b] + c_4 a_a a_b, \nb \\
T^{matter}_{ab} &=&  \frac{- 2}{\sqrt{-g}} \frac{\delta \left( \sqrt{-g} L_{matter} \right)}{\delta g_{ab}}.
\lb{fieldeqs}
\eqn

Later, when we solve the field equations (\ref{EA}), we use the equations 
(\ref{LagMul})-(\ref{aa}) in the process of simplification. Thus in the paper (as in the equations (\ref{G11})-(\ref{G44}) below) we seem to solve only the dynamical equations, but in fact we are also solving the equations arising from the variations of the action with respect to $\lambda$ and $u^a$.

In a more general situation, the Lagrangian of GR theory is recovered if and only if the coupling constants are identically zero, e.g., $c_1=c_2=c_3=c_4=0$, 
{considering} the equations 
{(\ref{Kab}) and (\ref{LagMul})}.

We will assume  the most general static cylindrically symmetric metric is given by
\bq
ds^2= -A(r) dt^2 +B(r) \left(dr^2 + dz^2\right) +C(r) d\phi^2 ,
\lb{ds2}
\eq
and we assume the indices of the Riemann and Einstein tensors are $(1,2,3,4)$, corresponding to the coordinates $(r,\phi,z,t)$, respectively.

An important quantity to be computed is the Kretschmann scalar. For this metric, it is  given by
\bqn
K=\frac{1}{4B^6 A^4 C^4}&& \left[ 4 A^4 C^4 B''^2 B^2-8 A^4 C^4 B'' B B'^2+4 A^4 C^4 B'^4+ \right.\nb\\
&&\left. 2 A'^2 B'^2 B^2 A^2 C^4+2 B'^2 C'^2 B^2 A^4 C^2+4 B^4 C^4 A''^2 A^2- \right.\nb\\
&&\left. 4 B^3 C^4 A'' A^2 A' B'-4 B^4 C^4 A'' A A'^2+2 B^3 C^4 A'^3 B' A+ \right.\nb\\
&&\left. B^4 C^4 A'^4+A'^2 C'^2 B^4 A^2 C^2+4 B^4 A^4 C''^2 C^2-\right.\nb\\
&&\left. 4 B^3 A^4 C'' C^2 B' C'-4 B^4 A^4 C'' C C'^2+2 B^3 A^4 B' C'^3 C+\right.\nb\\
&&\left. B^4 A^4 C'^4\right].
\lb{K}
\eqn

In accordance with equation (\ref{LagMul}), the aether field is assumed unitary, timelike and constant, chosen as
\bq
u^a=\left[ a(r),0,0,b(r)\right].
\eq

Imposing condition equation (\ref{LagMul}), we can eliminate $b(r)$,
\bq
u^a = \left[ a(r),0,0,\pm \frac{\sqrt{A(r) [a(r)^2 B(r)+1] }}{A(r)}\right],
\lb{uar}
\eq
where we have chosen the positive sign, hereinafter, without loss of generality.

The time-translation Killing vector of the metric (\ref{ds2}) is giving by
\bq
{\chi}^{\alpha} = (0, 0, 0, -1).
\eq
The Killing ($r_{kh}$) \cite{Bardeen1973} and the universal ($r_{uh}$) horizon \cite{Wang2015} \cite{Berglund2012} are obtained 
finding the largest root of
\bq
{\chi}^{\alpha} {\chi}_{\alpha} = 0,
\eq
and
\bq
{\chi}^{\alpha} {u}_{\alpha} = 0,
\eq
respectively, where ${\chi}^{\alpha}$ is the time-translation Killing vector. In our case, 
\bq
{\chi}^{\alpha} {\chi}_{\alpha} =-A(r),
\lb{r_{kh}}
\eq
\bq
{\chi}^{\alpha} {u}_{\alpha} = {A(r)\, b(r)}.
\lb{r_{uh}}
\eq

Assuming (\ref{ds2}), we compute the different terms in the field equations (\ref{fieldeqs}), giving 

\bqn
G_{11}&&=\frac{1}{8A^2 (a^2 B+1) C^2 B}\times\nb\\
&&\left\{ \left[ -(a^2 B+1) C^2 B^2 a^2 a'^2-4 A (a^2 B+1) C (\frac{1}{2} C B' a^2 B+\right.\right.\nb\\
&&\left.\left. B^2 C a a') A'-4 A^2 (C^2 (\frac{1}{2} a^2 B+\frac{1}{2}) a^2 B'^2+2 C^2 (\frac{1}{2} a^2 B+\frac{1}{2}) B a A' B'+ \right.\right.\nb\\
&&\left.\left. \frac{1}{4} B^2 ((4 (a^2 B+1)) C^2 A'^2+C'^2 a^2 (a^2 B+1)) \right] c_{13}+ \right.\nb\\
&&\left.\left[ (-(a^2 B+1) C^2 B (-a^2 B-1) A'^2-4 A (a^2 B+1) C (-\frac{1}{2} C B' a^2 B- \right.\right.\nb\\
&&\left.\left. B^2 C a A') A'-4 A^2 (-\frac{1}{4} C^2 a^4 B B'^2-C^2 a^3 B^2 A' B'-B^3 C^2 a^2 A'^2) \right] c_{14}+ \right.\nb\\
&&\left.\left[ -(a^2 B+1) C^2 B^2 a^2 A'^2-4 A (a^2 B+1) C (C B' a^2 B+(\frac{1}{2} (2 B C a A'+\right.\right.\nb\\
&&\left.\left. C' a^2 B)) B) A'-4 A^2 ((a^2 B+1) C^2 a^2 B'^2+C (2 C (a^2 B+1) B a A'+ \right.\right.\nb\\
&&\left.\left. C' a^2 B (a^2 B+1)) B'+\frac{1}{4} B^2 (4 (a^2 B+1) C^2 A'^2+ \right.\right.\nb\\
&&\left.\left. 4 C' C a (a^2 B+1) A'+C'^2 a^2 (a^2 B+1))) \right] c_2+ \right.\nb\\
&&\left.\left[ (-4 A (a^2 B+1) C (-\frac{1}{2} C B'-\frac{1}{2} C' B) A'+2 C A^2 B' C' (a^2 B+1)) \right] \right\},\lb{G11}\nb
\eqn
\bqn
G_{14}&&= \frac{1}{4\sqrt{A (a^2 B+1)} A (a^2 B+1) B^2 C^2} \times\nb\\
&&\left\{ \left[ -2 C^2 A a B^2 (a^2 B+1)^2 A''-4 A^2 (a^2 B+1) (\frac{1}{2} a^2 B+\frac{1}{2}) C^2 B a B''- \right.\right.\nb\\
&&\left.\left. 4 A^2 (a^2 B+1)^2 C^2 B^2 a''+2 C^2 a B^2 (a^2 B+1)^2 A'^2- \right.\right.\nb\\
&&\left.\left. A (a^2 B+1) C (C (a^2 B+1) a B'+(a (a^2 B+1) C'+ \right.\right.\nb\\
&&\left.\left. 2 C A' (a^2 B+1)) B) B A'+4 A^2 (C^2 (\frac{1}{2} a^4 B^2+a^2 B+\frac{1}{2}) a B'^2- \right.\right.\nb\\
&&\left.\left. \frac{1}{4} C ((a^2 B+1)^2 a C'+4 C (a^4 B^2+2 a^2 B+1) A') B B'+ \right.\right.\nb\\
&&\left.\left. \frac{1}{2} B^2 (\frac{1}{2} (a^2 B+1)^2 a C'^2-C A' (a^2 B+1)^2 C')) \right] c_{13} + \right.\nb\\
&&\left.\left[ 2 C^2 A a B^2 (a^2 B+1)^2 A''+2 A^2 (a^2 B+1) a^3 B^2 C^2 B''+ \right.\right.\nb\\
&&\left.\left. 4 A^2 (a^2 B+1) C^2 B^3 a^2 a''-2 C^2 a B^2 (a^2 B+1)^2 A'^2- \right.\right.\nb\\
&&\left.\left. A (a^2 B+1) C (-C a^3 B B'+(-a (a^2 B+1) C'- \right.\right.\nb\\
&&\left.\left. 2 C a' a^2 B) B) B A'+4 A^2 (-\frac{1}{4} C^2 a^5 B^2 B'^2-\frac{1}{4} C (-(a^2 B+1) a^3 B C'+ \right.\right.\nb\\
&&\left.\left. 4 C (-a^4 B^2-2 a^2 B) A') B B'+\frac{1}{2} B^2 (C a' (a^2 B+1) a^2 B C'+ \right.\right.\nb\\
&&\left.\left. 2 C^2 a'^2 a B)) \right] c_{14}+ \right.\nb\\
&&\left.\left[ -2 C^2 A a B^2 (a^2 B+1)^2 A''-4 A^2 (a^2 B+1)^2 C^2 B a B''- \right.\right.\nb\\
&&\left.\left. 2 A^2 B^2 C a (a^2 B+1)^2 C''-4 A^2 (a^2 B+1)^2 C^2 B^2 a''+ \right.\right.\nb\\
&&\left.\left. 2 C^2 a B^2 (a^2 B+1)^2 A'^2-2 A (a^2 B+1)^2 C^2 a' B^2 A'+ \right.\right.\nb\\
&&\left.\left. 4 A^2 (C^2 (a^4 B^2+2 a^2 B+1) a B'^2-C^2 (a^4 B^2+2 a^2 B+1) a' B B'+ \right.\right.\nb\\
&&\left.\left. \frac{1}{2} B^2 ((a^2 B+1)^2 a C'^2-C a' (a^2 B+1)^2 C')) \right]  c_2 \right\},\lb{G14}
\eqn
\bqn
G_{22}&&=\frac{1}{8A^2 (a^2 B+1) B^3 C}\times\nb\\
&&\left\{ \left[ -4 A^2 C a^2 B^3 (a^2 B+1) C''+a^2 B^3 (a^2 B+1) C^2 A'^2-\right.\right.\nb\\
&&\left.\left. 4 A (a^2 B+1) C (-\frac{1}{2} C a B'+(\frac{1}{2} (-2 C a'+C' a)) B) B^2 a A'+\right.\right.\nb\\
&&\left.\left. 4 A^2 ((\frac{1}{2} a^4 B^2+\frac{1}{2} a^2 B) C^2 B'^2-C (4 C (-\frac{1}{4} a^2 B-\frac{1}{4}) a'+\right.\right.\nb\\
&&\left.\left. a (a^2 B+1) C') B^2 a B'+\frac{3}{4} B^3 (-\frac{4}{3} C^2 (-a^2 B-1) a'^2-\right.\right.\nb\\
&&\left.\left. \frac{8}{3} C' C a (a^2 B+1) a'+C'^2 a^2 (a^2 B+1)) \right] c_{13}+\right.\nb\\
&&\left.\left[ 3 (-\frac{1}{3} a^2 B-\frac{1}{3})) (a^2 B+1) C^2 B^2 A'^2-\right.\right.\nb\\
&&\left.\left. 4 A (a^2 B+1) C (\frac{1}{2} C a B'+C A' B) B^2 a A'+4 A^2 (-\frac{1}{4} a^4 B^2 C^2 B'^2-\right.\right.\nb\\
&&\left.\left. C^2 a^3 B^3 a' B'-B^4 C^2 a^2 a'^2) \right] c_{14}+\right.\nb\\
&&\left.\left[ -4 A B^3 C^2 (a^2 B+1) a^2 A''-8 A^2 a^2 B^2 (a^2 B+1) C^2 B''-\right.\right.\nb\\
&&\left.\left.  4 A^2 C a^2 B^3 (a^2 B+1) C''- 8 A^2 B^3 C^2 a (a^2 B+1) a''+\right.\right.\nb\\
&&\left.\left.  3 a^2 B^3 (a^2 B+1) C^2 A'^2-4 A (a^2 B+1) C (C a B'+\right.\right.\nb\\
&&\left.\left.  (\frac{1}{2} (4 C a'+C' a)) B) B^2 a A'+4 A^2 ((a^4 B^2+a^2 B) C^2 B'^2-\right.\right.\nb\\
&&\left.\left.  C (4 C a' (a^2 B+1)+a (a^2 B+1) C') B^2 a B'+\right.\right.\nb\\
&&\left.\left.  \frac{3}{4} B^3 (-(\frac{4}{3} (a^2 B+1)) C^2 a'^2-\frac{8}{3} C' C a (a^2 B+1) A'+\right.\right.\nb\\
&&\left.\left.  C'^2 a^2 (a^2 B+1))) \right] c_2+\right.\nb\\
&&\left.\left[  4 A B^2 C^2 (a^2 B+1) A''+(4 (a^2 B+1)) A^2 C^2 B B''+\right.\right.\nb\\
&&\left.\left.  (3 (-\frac{2}{3} a^2 B-\frac{2}{3})) C^2 B^2 A'^2+4 A^2 C^2 (-a^2 B-1) B'^2 \right] \right\},\lb{G22}
\eqn
\bqn
G_{33}&&= \frac{1}{8A^2 (a^2 B+1) C^2 B}\times\nb\\
&&\left\{ \left[ -4 A^2 a^2 B (a^2 B+1) C^2 B''+(a^2 B+1) C^2 B^2 a^2 A'^2+ \right.\right.\nb\\
&&\left.\left.4 A (a^2 B+1) C^2 B^2 a' a A'+4 A^2 (C^2 (\frac{1}{2} a^2 B+\frac{1}{2}) a^2 B'^2- \right.\right.\nb\\
&&\left.\left.C (\frac{1}{2} C' a^2 B (a^2 B+1)+(4 (\frac{1}{4} a^2 B+\frac{1}{4})) C a' B a) B'+\right.\right.\nb\\
&&\left.\left. (\frac{3}{4} (\frac{1}{3} a^2 B (a^2 B+1) C'^2-\frac{4}{3} C^2 (-a^2 B-1) a'^2 B)) B) \right] c_{13}+ \right.\nb\\
&&\left.\left[ 3 (-\frac{1}{3} a^2 B-\frac{1}{3})) (a^2 B+1) C^2 B A'^2-\right.\right.\nb\\
&&\left.\left. 4 A (a^2 B+1) C (\frac{1}{2} C B' a^2 B+B^2 C a a') A'+\right.\right.\nb\\
&&\left.\left. 4 A^2 (-\frac{1}{4} C^2 a^4 B B'^2-C^2 a^3 B^2 a' B'-B^3 C^2 a^2 a'^2) \right] c_{14}+ \right.\nb\\
&&\left.\left[ -4 A (a^2 B+1) C^2 B^2 a^2 A''-8 A^2 a^2 B (a^2 B+1) C^2 B''-\right.\right.\nb\\
&&\left.\left.  4 A^2 B^2 C (a^2 B+1) a^2 C''-8 a C^2 A^2 B^2 a'' (a^2 B+1)+\right.\right.\nb\\
&&\left.\left.  (3 (a^2 B+1)) C^2 B^2 a^2 A'^2-4 A (a^2 B+1) C (C B' a^2 B+\right.\right.\nb\\
&&\left.\left.  \frac{1}{2} B (4 B C a a'+C' a^2 B)) A'+4 A^2 ((a^2 B+1) C^2 a^2 B'^2-\right.\right.\nb\\
&&\left.\left.  C (C' a^2 B (a^2 B+1)+4 (a^2 B+1) C a' B a) B'+\right.\right.\nb\\
&&\left.\left.  (\frac{3}{4} (a^2 B (a^2 B+1) C'^2-\frac{8}{3} (a^2 B+1) C a' B a C'-\right.\right.\nb\\
&&\left.\left.  \frac{4}{3} (a^2 B+1) C^2 a'^2 B)) B ) \right] c_2+\right.\nb\\
&&\left.\left[ (4 A'' C^2 B A (a^2 B+1)+4 C'' C B A^2 (a^2 B+1)+\right.\right.\nb\\
&&\left.\left.  (3 (-\frac{2}{3} a^2 B-\frac{2}{3})) C^2 B A'^2-4 A (a^2 B+1) C (\frac{1}{2} C B'-\right.\right.\nb\\
&&\left.\left.  \frac{1}{2} C' B) A'+4 A^2 (-C (\frac{1}{2} a^2 B+\frac{1}{2}) C' B'+\right.\right.\nb\\
&&\left.\left. (\frac{3}{4} (-\frac{2}{3} a^2 B-\frac{2}{3})) C'^2 B) \right]\right\},\lb{G33}
\eqn
\bqn
G_{44}&&= \frac{1}{8 A (a^2 B+1) B^3 C^2 } \times \nb\\
&&\left\{ \left[ 4 A^2 a^2 B^2 (a^2 B+1) C^2 B''+4 A B^3 C^2 (a^2 B+1) a^2 A''+\right.\right.\nb\\
&&\left.\left.8 A^2 B^3 C^2 a (a^2 B+1) a''-\right.\right.\nb\\
&&\left.\left. 3 a^2 B^3 (a^2 B+1) C^2 A'^2+4 A (a^2 B+1) (C a^2 B'+\right.\right.\nb\\
&&\left.\left. \frac{1}{2} C' a^2 B+2 B C a a') C B^2 A'-4 A^2 ((\frac{1}{2} a^4 B^2+\frac{1}{2} a^2 B) C^2 B'^2-\right.\right.\nb\\
&&\left.\left. ((\frac{1}{2} a^2 B+\frac{1}{2}) a C'+4 C (\frac{3}{4} a^2 B+\frac{3}{4}) a') C B^2 a B'+\right.\right.\nb\\
&&\left.\left. \frac{3}{4} B^2 (\frac{1}{3} a^2 B (a^2 B+1) C'^2-(\frac{8}{3} (\frac{1}{2} a^2 B+\frac{1}{2})) C a' B a C'-\right.\right.\nb\\
&&\left.\left. \frac{4}{3} C^2 (a^2 B+1) a'^2 B) ) \right] c_{13}+\right.\nb\\
&&\left.\left[ (-4 A^2 a^2 B^2 (a^2 B+1) C^2 B''+4 A B^2 C^2 (a^2 B+1) (-a^2 B-1) A''-\right.\right.\nb\\
&&\left.\left. 8 A^2 B^3 C^2 a (a^2 B+1) a''-3 C^2 (a^2 B+1) B^2 (-a^2 B-1) A'^2+\right.\right.\nb\\
&&\left.\left. 4 A (a^2 B+1) (-C a^2 B'+(-\frac{1}{2} a^2 B-\frac{1}{2}) C'-2 B C a a') C B^2 A'-\right.\right.\nb\\
&&\left.\left. 4 A^2 (-\frac{1}{4} a^4 B^2 C^2 B'^2-((-\frac{1}{2} a^2 B-\frac{1}{2}) a C'+\right.\right.\nb\\
&&\left.\left. 4 C (-\frac{3}{4} a^2 B-1) a') C B^2 a B'+\frac{3}{4} B^2 (-(\frac{8}{3} (-\frac{1}{2} a^2 B-\frac{1}{2})) C a' B a C'-\right.\right.\nb\\
&&\left.\left. \frac{4}{3} C^2 (-a^2 B-2) a'^2 B)) \right] c_{14}+\right.\nb\\
&&\left.\left[ 8 A^2 a^2 B^2 (a^2 B+1) C^2 B''+4 A B^3 C^2 (a^2 B+1) a^2 A''+\right.\right.\nb\\
&&\left.\left. 8 A^2 B^3 C^2 a (a^2 B+1) a''+4 A^2 C a^2 B^3 (a^2 B+1) C''-\right.\right.\nb\\
&&\left.\left. 3 a^2 B^3 (a^2 B+1) C^2 A'^2+4 A (a^2 B+1) (C a^2 B'+\frac{1}{2} C' a^2 B+\right.\right.\nb\\
&&\left.\left. 2 B C a a') C B^2 A'-4 A^2 ((a^4 B^2+a^2 B) C^2 B'^2-C (4 C a' (a^2 B+1)+\right.\right.\nb\\
&&\left.\left. a (a^2 B+1) C') B^2 a B'+\frac{3}{4} B^2 (a^2 B (a^2 B+1) C'^2-\right.\right.\nb\\
&&\left.\left. \frac{8}{3} a' B C a (a^2 B+1) C'-\frac{4}{3} C^2 (a^2 B+1) a'^2 B)) \right] c_2+\right.\nb\\
&&\left.\left[ -4 (a^2 B+1) A^2 C^2 B B''-4 A^2 C'' C B^2 (a^2 B+1)-\right.\right.\nb\\
&&\left.\left.  4 A^2 (C^2 (-a^2 B-1) B'^2+\frac{3}{4} B^2 (-\frac{2}{3} a^2 B-\frac{2}{3}) C'^2 \right]\right\},\lb{G44}
\eqn
where the symbol prime denotes the derivative with respect to the coordinate $r$. We assume also $c_{13}=c_1+c_3$ and $c_{14}=c_1+c_4$. Read the Appendix to see the
comparison with the spherical symmetry case.

\section{A short note on black Hole thermodynamics}

We briefly discuss black hole thermodynamics for completeness. The essential ingredient is the existence of horizons: the usual Killing horizon \cite{Bardeen1973} in the relativistic case  and the universal horizon \cite{Wang2015} \cite{Berglund2012} in Lorentz-violating theories  like the one we are considering here.  For more discussion of black hole thermodynamics in EA theory, we refer readers to \cite{Foster2006} \cite{Berglund:2012fk} \cite{Bhattacharyya2014} \cite{Ding2016a} \cite{Ding:2018whp}\cite{Chan2022}. Recently, the thermodynamics of black holes in Einstein-Aether-Maxwell theory was investigated using the solution phase-space method in \cite{Ding:2020bwa}.
From the equations (37) and (39) of the reference \cite{Ding:2020bwa}, we have the surface gravity as
\bqn
\kappa_{uh} &=& \frac{1}{2} u^b (u^a {\chi}{a}){;b} , \Big|_{r=r_{uh}},
\lb{termk}
\eqn
where the semicolon denotes the covariant derivative and $r_{uh}$ is the universal horizon.
Calculating this quantity, we get
\bqn
\kappa_{uh}=-\frac {\epsilon a \left( A’ a^{2}B + A’ +2A a B  A’ +A a^{2}B’  \right)  }{4\sqrt {A  \left( a  ^{2}B +1 \right) }} \Big|_{r=r_{uh}}.
\eqn
Following their results, equation (63) of \cite{Ding:2020bwa},  we can directly write down the temperature for the universal horizon as
\bqn
T_{uh} &=& \frac{\kappa_{uh}}{2 \pi}.
\lb{termu}
\eqn
The equations above are exactly the same as in GR. However, for a non-static aether, one may have to redefine surface gravity because of the aether vector field contribution \cite{Ding:2020bwa}.

\section{{\bf Case 1: The General Solution} ${\bf c_2 \ne -c_{13}}$, ${\bf c_{14} \ne 0}$}

Solving simultaneously the field equations (\ref{G11})-(\ref{G44}) we obtain only one possible metric solution, thus
\bqn
A &=&{{2}^{-8 \Sigma} \left( {\frac {R}{\Sigma}} \right) ^{4 \Sigma} } ,\nb\\
B &=&R ^{-4 \Sigma  \left( 1+ \left( c_{14}-2 \right) \Sigma \right) }C_2 ,\nb\\
C &=&\frac{1}{16} {\frac {C_1 {2}^{8\Sigma}}{{C_3}^{2}} \left( {\frac {R}{\Sigma}} \right) ^{-4 \Sigma+2}},\lb{solgeral}
\eqn
with three different aether vectors,
\bqn
a_1 &=&{\frac {\epsilon }{\sqrt {-  C_2 c_{13}}}}R ^{2 \Sigma  \left( 1+ \left( c_{14}-2 \right) \Sigma \right)},\\
b_1 &=&\sqrt {{\frac { \left( -1+c_{13} \right) }{c_{13}} }} {2}^{4\Sigma}\left( {\frac {R}{\Sigma}} \right) ^{-2 \Sigma},\\
a_2&=&{\frac {\epsilon  \sqrt { \left( c_{14}-2 \right)  \left( c_2+c_{13} \right) }}{\sqrt {C_2  s_3 }}}R ^{2 \Sigma  \left( c_{14} \Sigma-2 \Sigma+1 \right) },\\
b_2&=&\sqrt {{\frac {c_{14}  \left( -3 c_{2}+c_{13}+{c_{13}}^{2}-2+3 c_{2} c_{13} \right) }{s_3}}}{2}^{4\Sigma} \left( {\frac {R}{\Sigma}} \right) ^{-2 \Sigma},\\
a_3&=&{\frac {\epsilon \sqrt {-c_{2}-c_{13}}}{\sqrt { C_2  \left( c_{2}+c_{13}-c_{14} \right) }}}R ^{2 \Sigma  \left( c_{14} \Sigma-2 \Sigma+1 \right) },\\
b_3&=&\sqrt {-{\frac {c_{14}}{c_{2}+c_{13}-c_{14}}}}{2}^{4\Sigma} \left( {\frac {R}{\Sigma}} \right) ^{-2 \Sigma},
\eqn
where $s_3= c_{13}^2 c_{14}+3 c_{13} c_{14} c_{2}-4 c_{14} c_{2}+2 c_{13}-2 c_{14}+2 c_{2}$, and
\bqn
&&\Sigma= \nonumber\\
&&\left[ 1-\sqrt {{\frac {c_{14}  \left( 1-c_{13} \right) }{c_{13}+c_{2}}}}-\sqrt {c_{14}-3+{\frac {c_{14} (c_{2}+1)}{c_{13}+c_{2}}}- {\frac {2 }{c_{13}+c_{2}}{\frac { c_{14}  \left( 1-c_{13} \right)}{\sqrt {{\frac {c_{14} \left( 1-c_{13} \right) }{c_{13}+c_{2}}}}}}}} \right] ^{-1},\nonumber\\
\eqn
and, hereinafter, $C_1$, $C_2$, $C_3$, $C_4$ and $C_5$ are arbitrary constants of integration
and
\bq
R=C_3 r + C_4.
\lb{R}
\eq
If $c_{14}=0$ then $\Sigma$ is imaginary, thus $c_{14} \ne 0$. If $c_2=-c_{13}$ then $\Sigma$
diverges, thus $c_2 + c_{13} \ne 0$.
We can note that the solution above admits the particular case $c_2=0$
for all the aether vectors, whereas the particular case $c_{13}=0$ excludes
the aether vector corresponding to the components $a_1$ and $b_1$.
Furthermore, we can make the choices $c_2=0$ and $c_{13}=0$ separately in the 
field equations (\ref{G11})-(\ref{G44}), indicating that these choices lead us
to other families of solutions, i.e., these particular cases emerge from bifurcations 
in the field equations.

If $c_2=0$ then we have
\bqn
&&\Sigma_{1}=\Sigma(c_2=0)=\nb\\
&& \left[ 1-\sqrt {-{\frac {c_{14}  \left( -1+c_{13} \right) }{c_{13}}}}-
\sqrt {c_{14} -3+\frac{c_{14}}{c_{13}}+ \frac{ \left( -2 c_{14}+2 c_{13} c_{14} \right)} {c_{13}\sqrt {-{\frac {c_{14}  \left( -1+c_{13} \right) }{c_{13}}}}}} \right] ^{-1},\nb\\
a_1&=&{\frac {\epsilon }{\sqrt {-C_2 c_{13}}}} R ^{2 \Sigma_{1}  \left( -2 \Sigma_{1}+1+c_{14} \Sigma_{1} \right) },\\
b_1&=&\sqrt {{\frac {-1+c_{13}}{c_{13}}}} {2}^{4 \Sigma_{1}}\left( {\frac {R}{\Sigma_{1}}} \right) ^{-2 \Sigma_{1}},\\
a_2&=&{\frac {\epsilon  \sqrt { \left( -2+c_{14} \right) c_{13}}}{\sqrt {C_2  \left( 2 c_{13}+{c_{13}}^{2}c_{14}-2 c_{14} \right) }}}R ^{2 \Sigma_{1}  \left( -2 \Sigma_{1}+1+c_{14} \Sigma_{1} \right) },\\
b_2&=&\sqrt {{\frac {c_{14}  \left( c_{13}+{c_{13}}^{2}-2 \right) }{2 c_{13}+{c_{13}}^{2}c_{14}-2 c_{14}}}} {2}^{4 \Sigma_{1}}\left( {\frac {R}{\Sigma_{1}}} \right) ^{-2 \Sigma_{1}},\\
a_3&=&{\frac {\epsilon  \sqrt {-c_{13}}}{\sqrt {C_2  \left( c_{13}-c_{14} \right) }}}R ^{-4 \Sigma_{1}  \left( -2 \Sigma_{1}+1+c_{14} \Sigma_{1} \right) },\\
b_3&=&\sqrt {-{\frac {c_{14}}{c_{13}-c_{14}}}}{2}^{4 \Sigma_{1}} \left( {\frac {R}{\Sigma_{1}}} \right) ^{-2 \Sigma_{1}}.
\eqn
If we compare the Case 2 below we can notice that the aether vectors are different 
to each other.
This means that we have a bifurcation in the Case 2. However, the metric has not this difference
since $\Sigma_{1}=\Sigma(c_2)=0$.

If $c_{13}=0$ then we have
\bqn
\Sigma_{2}&=&\Sigma(c_{13}=0)= \left[ 1-\sqrt {{\frac {c_{14}}{c_{2}}}}-
\sqrt { 2 c_{14} -3  +\frac{c_{14}}{c_2}  - \frac{  c_{14}}{c_2\sqrt{\frac {c_{14}}{c_{2}}}} } \right] ^{-1},\\
a_1&=&{\rm \,it\,\, diverges},\\
b_1&=&{\rm \,it\,\, diverges},\\
a_2&=&\frac{1}{2} {\frac {\epsilon  \sqrt {c_{2}  \left( -2+c_{14} \right) }\sqrt {2}}{\sqrt {-C_2  \left( -c_{2}+c_{14}+2 c_{14} c_{2} \right) }}}R ^{2 \Sigma_{2}  \left( -2 \Sigma_{2}+1+c_{14} \Sigma_{2} \right) },\\
b_2&=&\frac{1}{2} \sqrt {2}\sqrt {{\frac {c_{14}  \left( 2+3 c_{2} \right) }{-c_{2}+c_{14}+2 c_{14} c_{2}}}}{2}^{4 \Sigma_{2}} \left( {\frac {R}{\Sigma_{2}}} \right) ^{-2 \Sigma_{2}},\\
a_3&=&\epsilon  \sqrt {{\frac {c_{2}}{C_2  \left( c_{14}-c_{2} \right) }}}R ^{2 \Sigma_{2}  \left( -2 \Sigma_{2}+1+c_{14} \Sigma_{2} \right) },\\
b_3&=&\sqrt {{\frac {c_{14}}{c_{14}-c_{2}}}}{2}^{4 \Sigma_{2}} \left( {\frac {R}{\Sigma_{2}}} \right) ^{-2 \Sigma_{2}}.
\eqn
If we compare the Case 3 below we can notice that the aether vectors are different 
to each other.
This means that we have a bifurcation in the Case 3. However, the metric has not this difference
since $\Sigma_{2}=\Sigma(c_{13})=0$.

However, if $c_{14}=0$ then $\Sigma$ is not defined because it diverges and as well the aether vectors.
Thus, we can conclude that we cannot obtain directly the Levi-Civita spacetime assuming $c_{14}=0$
as in the work \cite{Chan2021}.

Let us determine the Killing and universal horizons by finding the largest root of
\bq
{\chi}^{\alpha} {\chi}_{\alpha} =-A=-2^{-8\Sigma} \Sigma^{-4\Sigma} R^{4 \Sigma}=0,
\lb{r_{kh1}}
\eq
and
\bqn
{\chi}^{\alpha} {u}_{\alpha} &=& A\, b_1= \sqrt {{\frac { \left( -1+c_{13}     \right) }{c_{13}} }}{2}^{-4\Sigma}\left( {\frac { R }{{\Sigma}}} \right) ^{2\Sigma}=0,\\
&=& A\, b_2 = \sqrt {{\frac { \left( c_{14}-2 \right) c_{13}+c_{14} c_{2}-2 c_{2}+s_{3}}{s_{3}}}} {{2}^{-4\Sigma} \left( {\frac { R }{{\Sigma}}}\right) ^{2\Sigma}}=0,\\
&=& A\, b_3 ={\frac {1}{\sqrt {c_{14}}}\sqrt {-{\frac {c_{14}}{c_{2}+c_{13}-c_{14}}}}{2}^{-4\Sigma}\left( {\frac {R}{\Sigma}} \right) ^{2 \Sigma}}=0,
\lb{r_{uh1}}
\eqn
thus, the horizons are
\bqn
r_{kh}=r_{uh}=-\frac{C_4}{C_3},
\eqn
where $C_3 C_4 <0$ in order to have positive horizon radii.

Let us assume, for the sake of simplicity 
and to compare the result of this work (radial component of the aether vector non-null) with our previous paper (radial component of the aether vector null) \cite{Chan2021}
that the arbitrary integrations are given by
\bqn
C_4 = 0,\\
C_3 = 1,\\
C_2 = 1,\\
C_1 = 1,
\eqn
then we rewrite the solution as
\bqn
A&=&2^{-8\Sigma} \Sigma^{-4\Sigma} r^{4 \Sigma},\\
B&=&r^{-4 (c_{14} \Sigma-2 \Sigma+1) \Sigma},\\
C&=&\delta^2 r^{2-4 \Sigma} ,\\
a_1&=&\frac{\epsilon   r^{2 \Sigma (1+(c_{14}-2) \Sigma)}}{\sqrt{-c_{13} }},\\
b_1&=& 2^{4\Sigma} \Sigma^{2\Sigma}\sqrt{\frac{(-1+c_{13}) }{c_{13}}} r^{-2 \Sigma},\\
a_2&=&{\frac {\epsilon \sqrt { \left( c_{14}-2 \right)  \left( {c_{2}}+c_{13} \right) }}{\sqrt {  s_3  r^{-4 \Sigma 
				\left( 1+ \left( c_{14}-2 \right) \Sigma \right) }}}},\\
b_2&=&{2}^{4\Sigma}\Sigma^{2\Sigma}\sqrt {{\frac { \left( c_{14}-2 \right) 
			c_{13}  +c_{14} c_2-2 c_2+s_3}{s_3}}}
{r}^{-2\Sigma},\\
a_3&=&{\frac {\epsilon \sqrt {-(c_{2}+c_{13})}}{\sqrt { r^{-4 \Sigma  \left( 1+ \left( c_{14}-2
				\right) \Sigma \right) } \left( c_{2}+c_{13}-c_{14} \right) 
}}},\\
b_3&=&{\frac {{2}^{4\Sigma}\Sigma^{2\Sigma}}{ {{r}}^{2\Sigma}}}\sqrt {-{\frac {{1}}{{c_2}+{c_{13}}-{c_{14}}}}},
\eqn
where $\epsilon=\pm 1$.

Redefining the coordinate time $t \rightarrow 2^{8\Sigma} \Sigma^{4\Sigma} t$,
and assuming that $\delta=2^{4\Sigma-2}\Sigma^{-2\Sigma-1}$,
provided that $\Sigma$ is real,  we can write the metric as a generalization of 
the LC metric, i.e.
\bq
A = r^{4 \Sigma},
\eq
\bq
B=r^{4\Sigma(2\Sigma-1-\Sigma c_{14})},
\eq
\bq
C= \delta^{2} r^{2-4 \Sigma},
\eq
\bq
ds^2= -r^{4 \Sigma} dt^2 +r^{4\Sigma(2\Sigma-1-\Sigma c_{14})} \left(dr^2 + dz^2\right) +\delta^{2} r^{2-4 \Sigma} d\phi^2,
\lb{ds3}
\eq
where $\Sigma=\Sigma(c_2,c_{13},c_{14})$ represents the linear energy
density of the cylindrical vacuum source in LC spacetime.
Note that it reduces to the LC metric if $c_{14}=0$ and $\delta$ is connected with an angular deficit. In this work $\Sigma$ is not
an arbitrary constant of integration of the field equations (\ref{G11})-(\ref{G44}), 
as it was in our previous paper \cite{Chan2021},
but a function of the aether parameters, i.e., $\Sigma=\Sigma(c_2,c_{13},c_{14})$.
This means that the linear energy density is defined by the aether parameters.

The Kretschmann scalar (see the caption of Figure \ref{table3} for this scalar for general
values of $C_3$ and $C_4$) is given by
\bqn
K=&&16 r^f\Sigma^2\times\nb\\ 
&&[(16\Sigma^4-8\Sigma^3+3\Sigma^2) c_{14}^2+ (64\Sigma^3-64\Sigma^4+4\Sigma-24\Sigma^2) c_{14}-\nb\\ 
&&96\Sigma^3-24\Sigma+64\Sigma^4+64\Sigma^2+4],
\eqn
\bq
r_{sing} = 0,\; \quad{\rm \quad for\quad f<0},
\eq
where
	\bq
	f={8\Sigma-16\Sigma^2+8\Sigma^2 c_{14}-4}=-4 [\,(4\Sigma^2-2\Sigma+1)\,-\,2 c_{14} \Sigma^2\,].
	\eq
	Note that $(4\Sigma^2-2\Sigma+1)$ is always positive for any value of $\Sigma$.
	Thus, the sign of $f$ is determined by the values of $c_{14}$.

\begin{figure}[!ht]
	\centering
	\includegraphics[width=6.5cm]{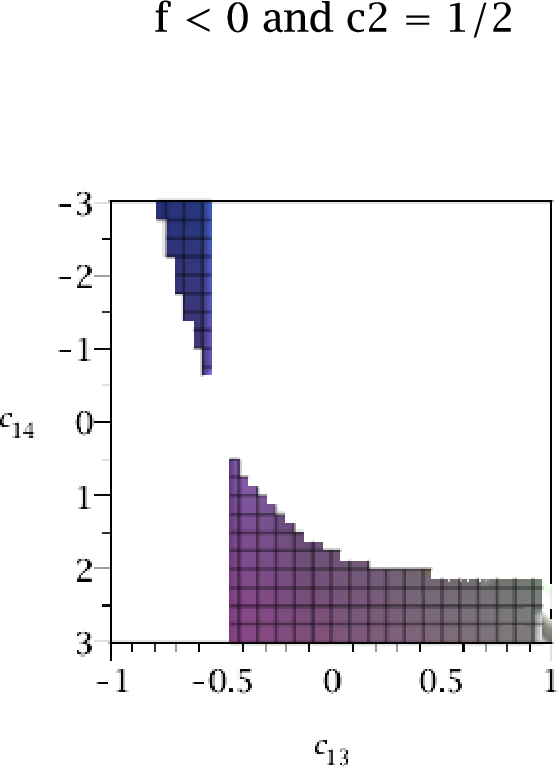}
	\includegraphics[width=6.5cm]{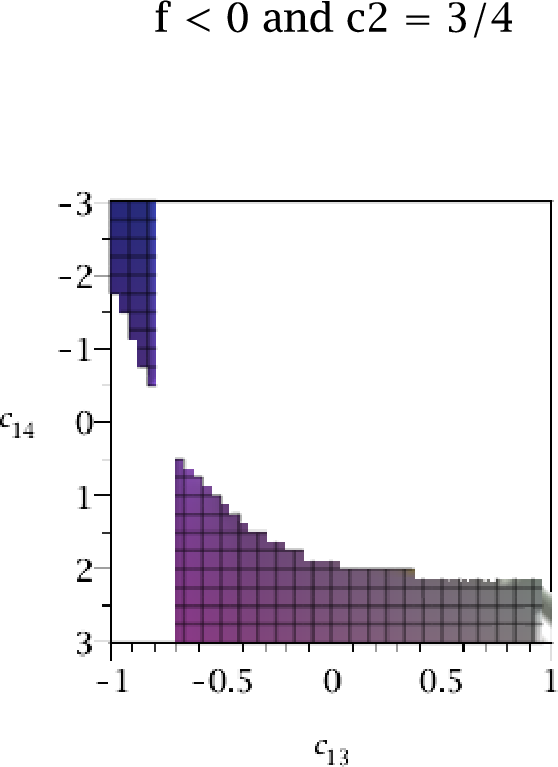}
	\includegraphics[width=6.5cm]{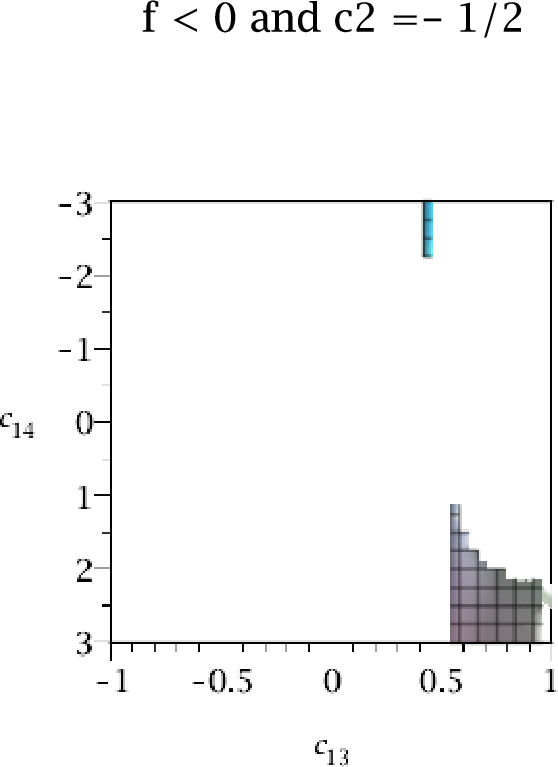}
	\includegraphics[width=6.5cm]{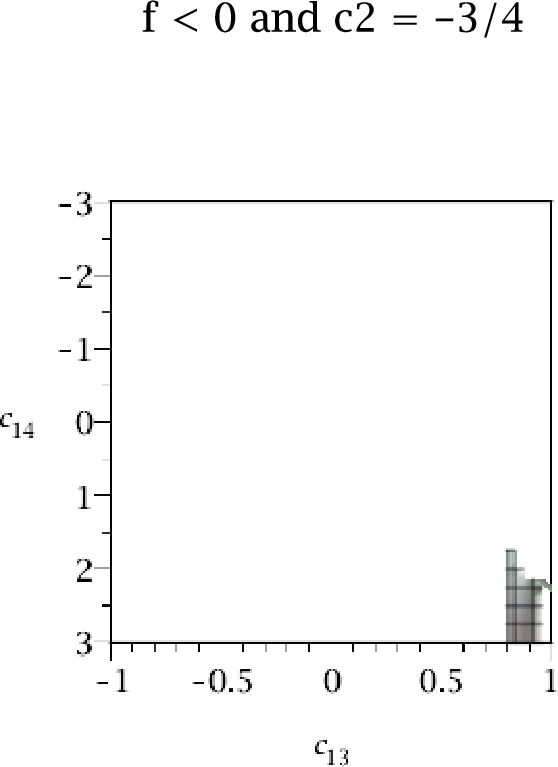}
	\caption{This figure shows the different combinations between 
{$\Sigma(c_2,c_{13},c_{14})$} and $c_{14}$ determining the sign of the power $f$, for the value $c_2 = 1/2,\, 3/4,\, -1/2$ and $-3/4$. The gray region indicates $f < 0$, and the white region indicates $f > 0$.}
	\label{fig1}
\end{figure}

Since the exponent of $r$, that is, $f$, is always negative for $\Sigma<\frac{1}{2}$ and for $c_{14}<2$, then we have $\lim_{r\rightarrow r_{sing}}K=+\infty$ and the spacetime is singular at $r=0$. On the other hand, for $\Sigma >1/2$, $f$ can be positive for some combinations of $c_{14}$ and $\Sigma$. The gray region in Figure \ref{fig1} includes the combinations of $c_{14}$ and $\Sigma(c_2,c_{13},c_{14})$ for what $f$ is positive and the white region, the combinations of $c_{14}$ and $\Sigma(c_2,c_{13},c_{14})$ for what $f$ is negative. Then, depending on the choice of $\Sigma$ and $c_{14}$ in the range $\Sigma>1/2$ and $c_{14}>3/2$, or $\Sigma<1/2$ and $c_{14}>2$, the spacetime can be not singular at $r=0$. This result is completely different from that obtained with the GR theory, where the axis $r=0$ is always singular for all values of $\Sigma$ different from $0$, $1/2$ and $\infty$, since the exponent $f$ is always negative if $c_{14}=0$ \cite{HerreraSantosTeixeira}. Then, we can say that the aether interferes in the global structure of the spacetime. 

In fact, to ensure cylindrical symmetry in the generalized LC metric (\ref{ds3}), the parameter $\Sigma$ must be restricted to the range $0\leq\Sigma\leq 1/2$. For $1/2<\Sigma<\infty$, the azimuthal variable $z$ and the angular variable $\phi$ must interchange their roles  \cite{HerreraSantosTeixeira}.

It is interesting to evaluate also the limits of the solutions when $\Sigma=0$ and $\Sigma=1/2$. For the first case, the solution corresponds to the Minkowski solution, although only locally, because the angular deficit changes some global properties of the metric. On the other hand, for $\Sigma=1/2$, the aether field vector prevents a plane-symmetric solution, differently from the analog in the GR theory, due to the presence of the parameter $c_{14}$, as can be seen in the resulting metric
\bq
ds^2= -r^2 dt^2 +r^{-c_{14}} \left(dr^2 + dz^2\right) +a^{-2} d\phi^2.
\lb{ds4}
\eq
Thus, the symmetry of the spacetime can be modified by the vector field, since we no longer have the Rindler flat spacetime, whose sections for each time "$t$" have planar symmetry, as foreseen by GR theory \cite{HerreraSantosTeixeira}.

\begin{figure}[!ht]
	\centering
	\includegraphics[width=6.5cm]{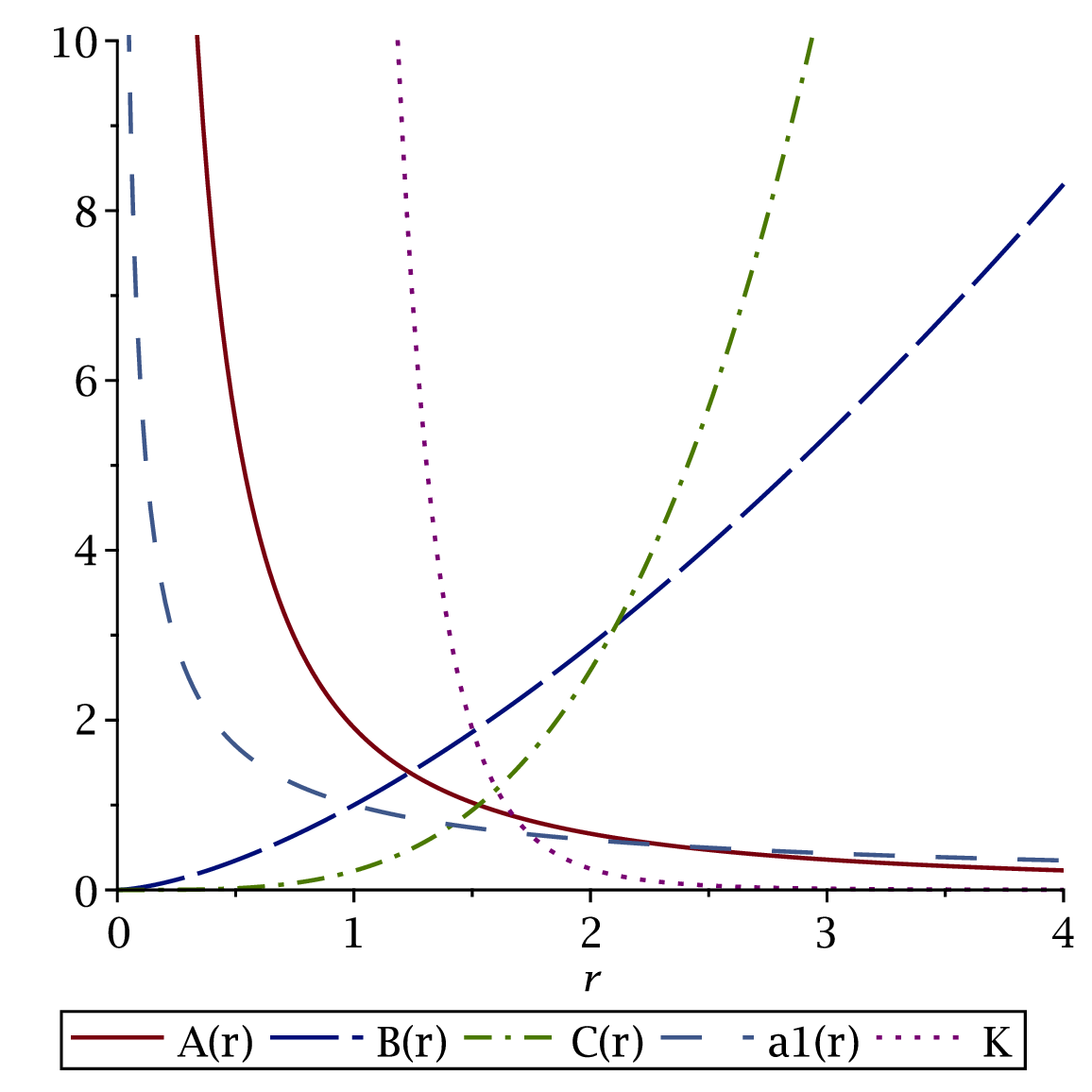}
	\includegraphics[width=6.5cm]{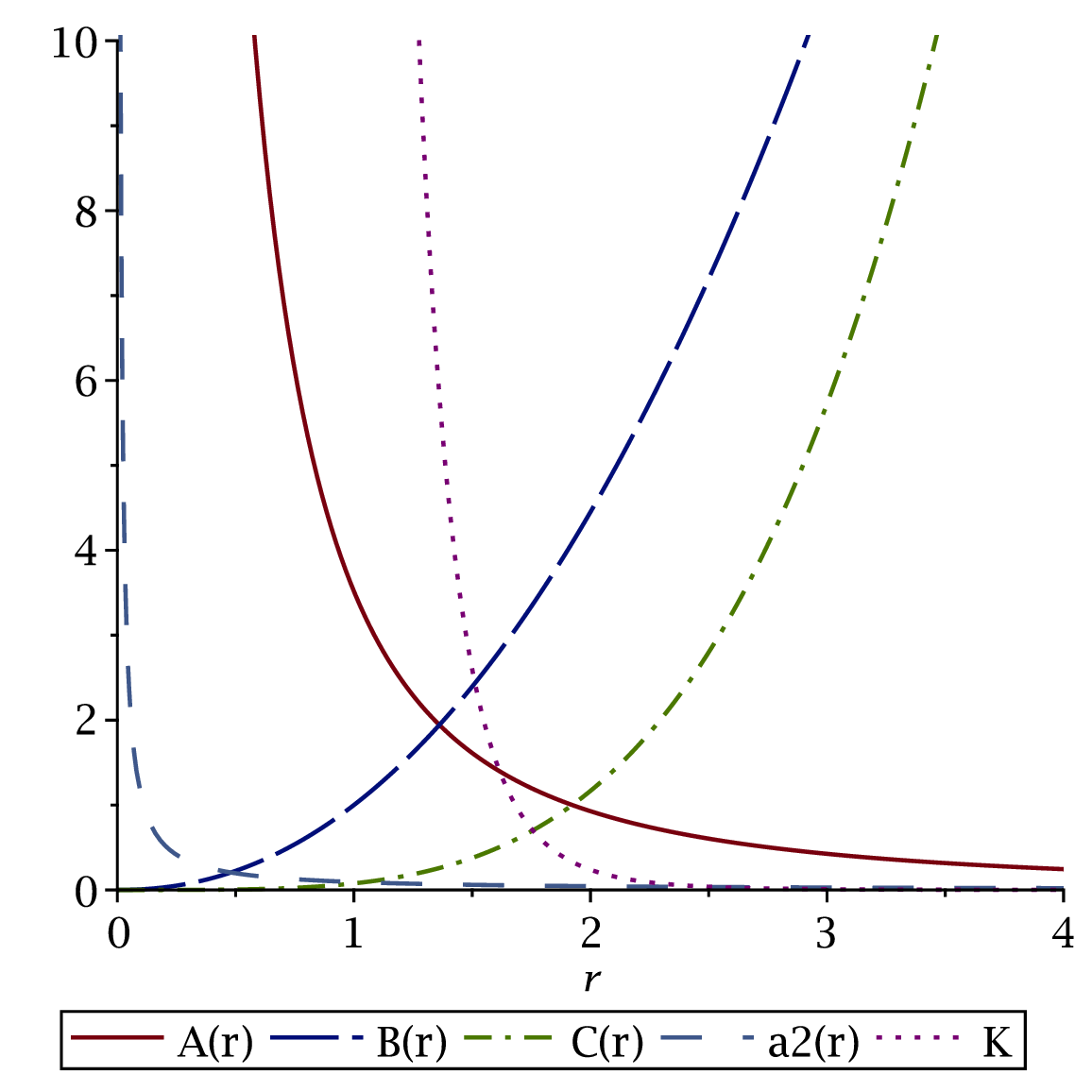} 
	\includegraphics[width=6.5cm]{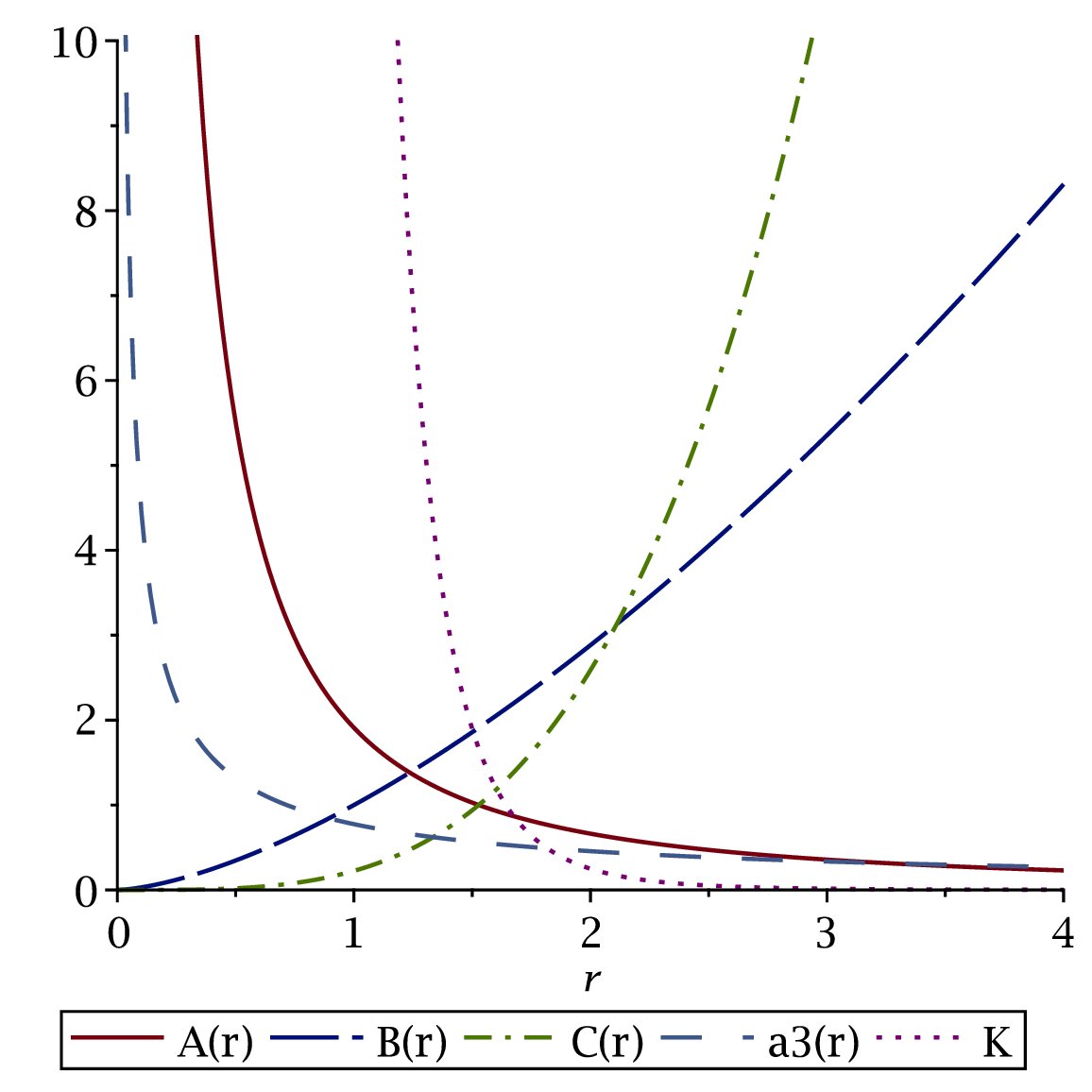}
	\caption{This figure shows 
		$A(r)$ (red solid line), $B(r)$ (blue dot-dashed line), 
		$C(r)$ (green dashed line), $a_1(r)$ ($c_{14} = 2$) or 
		$a_2(r)$ ($c_{14} = 1.75$) or $a_3(r)$ ($c_{14} = 2$)
		(blue space dashed line), $K(r)$ (red dotted line),
		for the values $c_2 = 1.75$, $c_{13} = -1$.}
	\label{fig2} 
\end{figure}

\begin{table*}
		\centering
		\begin{minipage}{100 mm}
			\caption{Summary of the Aether Parameters}
			\label{table1}
			\begin{tabular}{@{}|c|c|c|c|c|c|}
				\hline
				Case & $c_2$   & $c_{13}$& $c_{14}$& Solvable \\
				\hline
				1    & $\ne 0$ & $\ne 0$ & $\ne 0$ & yes [$\Sigma=\Sigma(c_2,c_{13},c_{14})$]\\
				\hline
				2    & $0$     & $\ne 0$ & $\ne 0$ & yes [$\Sigma_1=\Sigma(c_2=0)$] \\
				\hline
				3    & $\ne 0$ & $0$     & $\ne 0$ & yes [$\Sigma_2=\Sigma(c_{13}=0)$]\\
				\hline			
				4    & $\ne 0$ & $\ne 0$ &     $0$ & yes \\
				\hline
				5    & $0$     &  $0$    & $1$     & yes \\
				& $0$  &           & $0$      & $\ne 1$ no (\#) \\
				\hline
			\end{tabular}
			\medskip\\
(\#) The field equations are considered non-solvable when Maple 16 cannot analytically solve the system of differential equations.
		\end{minipage}
\end{table*}

\begin{table*}
		\centering
		\begin{minipage}{150 mm}
			\caption{Summary of the Killing and Universal Horizons}
			\label{table2}
			\begin{tabular}{@{}|c|c|c|c|c|c|}
				\hline
				Case & $b(r)$ & $r_{kh}$ & $r_{uh}$ & Kretschmann & Remarks\\
				\hline
				1    & $b_1$,$b_2$,$b_3$ & $-C_4/C_3$ & $-C_4/C_3$ & $K(r,\Sigma)$   & (*) \\
				\hline
				2    & $b_1$,$b_2$,$b_3$,$b_4$        & $-C_4/C_3$ & $-C_4/C_3$ & $K(r,\Sigma_1)$ & (*) \\
				\hline
				3    & $b_1$,$b_2$,$b_3$ & $-C_4/C_3$ & $-C_4/C_3$ & $K(r,\Sigma_2)$ & (*) \\
				\hline
				4    & $b_1$    		 &   $\nexists$     &      $\nexists$  & $K=C_0 {R}^{-{\frac{52}{7}}}$ & (\%) (@) \\
				& $b_2$ 		     & $-C_4/C_3$ & ${\frac {-C_4+2\,\epsilon\sqrt {C_5}}{C_3}}$          &   	 $K=0$ 		 &  If $C_5=0 \rightarrow a_2=0$\\
				&					 &					&				&				& If $C_5>0$: \\
				&					 &					&				&				& $\epsilon=+1$ if $C_4>0$  \\
				&					 &					&				&				& $\epsilon=-1$ if $C_4<0$  \\
				& $b_3$    		 &     $\nexists$   &		$\nexists$   & $K=\frac{3}{2}\,{\frac {{C_3}^{4}}{{C_2}^{2}}}$ & \\   
				\hline
				5    & $b_1$ &    $\nexists$   &     $\nexists$   & $K=\,{\frac {49152{C_3}^{4}}{ R ^{12}{C_2}^{2}}}$ & (@) \\
				& $b_2$ &	  $\nexists$	 &     $\nexists$	  & $K=-{\frac {63\,{C_3}^{4}}{4\, R ^{7}{C_2}^{2}}}$ & (@) \\
				\hline
			\end{tabular}
			\medskip\\
(*) $K(r,\Sigma)=16 R^{f(\Sigma)}\Sigma^2 [(16\Sigma^4-8\Sigma^3+3\Sigma^2) c_{14}^2+ (64\Sigma^3-64\Sigma^4+4\Sigma-24\Sigma^2) c_{14}-
96\Sigma^3-24\Sigma+64\Sigma^4+64\Sigma^2+4]$ where ${f(\Sigma)}={8\Sigma-16\Sigma^2+8\Sigma^2 c_{14}-4}$. We also assume that $f_i(\Sigma_i)=f(\Sigma_i)$ for $i=1..2$. See Table \ref{table1} for the definition of $\Sigma_1 ... \Sigma_2$. Depending on the sign of $f_i$, we can have a black hole. We assume that $C_3 C_4 <0$. For the universal horizon to be inside the Killing horizon \cite{Wang2015} \cite{Chan2022}. (\%) Assuming $C_0=\frac {1087111168\,{2}^{5/7}{7}^{4/7} C_3^4}{5764801\,{C_2}^{2}}$. (@) Possible naked singularity. 
		\end{minipage}
\end{table*}

\begin{table*}
		\centering
		\begin{minipage}{170 mm}
			\caption{Summary of the Surface Gravity}
			\label{table3}
			\begin{tabular}{@{}|c|c|c|c|}
				\hline
				Case & $a(r)$ & $\kappa_{uh}$ & Remarks\\
				\hline
				1    & $a_1$  & $-{\frac {{2}^{-4 \Sigma} R ^{-1+ \left( 2 c_{14}-4 \right) {\Sigma}^{2}+2 \Sigma}\Sigma C_3  \left( -1+c_{13} \right) }{\sqrt {-C_2  \left( -1+c_{13} \right) }c_{13}} \left( {\frac {R}{\Sigma}} \right)^{2 \Sigma}}$ & (*) \\
				& $a_2$  & $-{\frac {{2}^{-4 \Sigma} R ^{-1
							+ \left( 2 c_{14}-4 \right) {\Sigma}^{2}+2 \Sigma}\sqrt { \left( c_{14}-2 \right)  \left( c_2+c_{13} \right) }C_3  \left(  \left( c_{14}-2 \right)  \left( c_2+c_{13}
						\right) +s_4 \right) \Sigma}{\sqrt {C_2 s_4}s_4} \left( {\frac {R}{\Sigma}} \right) ^{2 \Sigma}}\times$ & \\
				&			&   ${\frac {1}{\sqrt {{\frac { \left( c_{14}-2 \right)  \left( c_2+c_{13} \right) +s_4}{s_4}}}}}$    & \\
				& $a_3$   & ${\frac {{2}^{-4 \Sigma} R ^{-1+ \left( 2 c_{14}-4 \right) {\Sigma}^{2}+2 \Sigma}\Sigma C_3 c_{14} \sqrt {-c_2-c_{13}}}{ \left( c_2+c_{13}-c_{14} \right) \sqrt {C_2  \left( c_2+c_{13}-c_{14} \right) }} \left( {\frac {R}{\Sigma}} \right) ^{2 \Sigma}{\frac {1}{\sqrt {-{\frac {c_{14}}{c_2+c_{13}-c_{14}}}}}}}$ & \\
				\hline 
				2    & $a_1$  & $-{\frac {{2}^{-4 \Sigma_1} R ^{-1+ \left( 2 c_{14}-4 \right) {\Sigma_1}^{2}+2 \Sigma_1}\Sigma_1 C_3  \left( c_{13}+1 \right) }{\sqrt {C_2 c_{13}}c_{13}} \left( {\frac {R}{\Sigma_1}} \right) ^{2 \Sigma_1}{\frac {1}{\sqrt {{\frac {c_{13}+1}{c_{13}}}}}}}$  & (**) \\
				& $a_2$  & ${\frac {{2}^{-4 \Sigma_1} R ^{-1+ \left( 2 c_{14}-4 \right) {\Sigma_1}^{2}+2 \Sigma_1}\sqrt {-C_2  \left( -c_{14}+c_{13} \right) c_{13}}\Sigma_1 C_3 c_{14}}{C_2  \left( -c_{14}+c_{13} \right) ^{2}} \left( {\frac {R}{\Sigma_1}} \right) ^{2 \Sigma_1}{\frac {1}{\sqrt {-{\frac {c_{14}}{-c_{14}+c_{13}}}}}}}$  &  \\
				& $a_3$  & $-{\frac {{2}^{-4 \Sigma_1} R ^{-1+ \left( 2 c_{14}-4 \right) {\Sigma_1}^{2}+2 \Sigma_1}\Sigma_1 C_3  \left( -1+c_{13} \right) }{\sqrt {-C_2  \left( -1+c_{13} \right) }c_{13}} \left( {\frac {R}{\Sigma_1}} \right) ^{2 \Sigma_1}}$  &  \\
				& $a_4$  & $-{\frac {{2}^{-4 \Sigma_1} R ^{-1+ \left( 2 c_{14}-4 \right) {\Sigma_1}^{2}+2 \Sigma_1} \left( {c_{13}}^{2}+c_{13}-2 \right) C_3 c_{14} \Sigma_1 \sqrt {C_2  \left( {c_{13}}^{2}c_{14}+2 c_{13}-2 c_{14} \right) c_{13}  \left( c_{14}-2 \right) }}{C_2  \left( {c_{13}}^{2}c_{14}+2 c_{13}-2 c_{14} \right) ^{2}} }\times$  &  \\
				&        &      $\left( {\frac {R}{\Sigma_1}} \right) ^{2 \Sigma_1}{\frac {1}{\sqrt {{\frac {c_{14}  \left( {c_{13}}^{2}+c_{13}-2 \right) }{{c_{13}}^{2}c_{14}+2 c_{13}-2 c_{14}}}}}}$               &  \\
				\hline
				3    & $a_1$  & $-\frac{1}{2} {\frac {{2}^{-4 } R ^{-1+ \left( 2 c_{14}-4 \right) {\Sigma_2}^{2}+2 \Sigma_2}\sqrt {C_2 c_2 c_{14}  \left( c_{14}+c_2 \right) }\Sigma_2 C_3  \left( 2 c_{14} c_2+c_{14}+c_2 \right) }{C_2 {c_2}^{2}{c_{14}}^{2}} \left( {\frac {R}{\Sigma_2}} \right) ^{2 \Sigma_2}}\times$ & (***) \\
				&			& ${\frac {1}{\sqrt {{\frac {2 c_{14} c_2+c_{14}+c_2}{c_{14} c_2}}}}}$ & \\		
				& $a_2$  & $-\frac{3}{2} {\frac {{2}^{-4 \Sigma_2} R ^{-1+ \left( 2 c_{14}-4 \right) {\Sigma_2}^{2}+2 \Sigma_2}c_{14} C_3  \left( c_2+\frac{2}{3} \right) \sqrt {-C_2  \left( 2 c_{14} c_2+c_{14}-c_2 \right) c_2  \left( c_{14}-2 \right) }\Sigma_2}{C_2  \left( 2 c_{14} c_2+c_{14}-c_2 \right) ^{2}} \left( {\frac {R}{\Sigma_2}} \right) ^{2 \Sigma_2}}\times$ &  \\
				&			& ${\frac {1}{\sqrt {{\frac {c_{14}  \left( 3 c_2+2 \right) }{2 c_{14} c_2+c_{14}-c_2}}}}}$ &  \\
				& $a_3$  & $-{\frac {{2}^{-4 \Sigma_2} R ^{-1+ \left( 2 c_{14}-4 \right) {\Sigma_2}^{2}+2 \Sigma_2}c_{14} \sqrt {C_2  \left( c_{14}-c_2 \right) c_2}\Sigma_2 C_3}{C_2  \left( c_{14}-c_2 \right) ^{2}} \left( {\frac {R}{\Sigma_2}} \right) ^{2\Sigma_2}{\frac {1}{\sqrt {{\frac {c_{14}}{c_{14}-c_2}}}}}}$ &   \\
				\hline
			\end{tabular}
			\medskip\\
We assume $\epsilon=1$ in this table for simplicity. (*) The exponent of $R$ is given by $g(\Sigma)=-1+ \left( 2\,c_{14}-4 \right) {\Sigma}^{2}+4\,\Sigma$. We can easily see that this is a positive, concave-down parabolic function if $0<\Sigma<2$.    (**) The exponent of $R$ is given by $g(\Sigma_1)=-1+ \left( 2\,c_{14}-4 \right) {\Sigma_1}^{2}+4\,\Sigma_1$. We can easily see that this is a positive, concave-down parabolic function if $0<\Sigma_1<2$. (***) The exponent of $R$ is given by $g(\Sigma_2)=-1+ \left( 2\,c_{14}-4 \right) {\Sigma_2}^{2}+4\,\Sigma_2$. We can easily see that this is a positive, concave-down parabolic function if $0<\Sigma_2<2$.      In all these cases, we have extreme BHs since the temperature is zero at the universal horizons, since $\kappa_{uh}=0$ at $R=0$, or $r_{uh}=-C_4/C_3$. We note that the Kretschmann scalar diverges at the universal horizon in the same intervals as $\Sigma, \Sigma_1, \Sigma_2$. 
		\end{minipage}
\end{table*}

Note that all the cases have Killing horizons, assuming that the arbitrary integration constants $C_3$ and $C_4$ obey the condition $C_3 C_4 < 0$, except for some of the aether vectors of Cases 4 ($b_1, b_3$) and 5 ($b_1, b_2$. On the other hand, universal horizons exist for almost all Cases, except for some aether vectors in Cases 4 ($b_1, b_3$) and 5 ($b_1, b_2$). Here we have two surprising results. Historically, introducing a radial component of the aether vector, as in spherical symmetry, was intended to ensure the existence of universal horizons \cite{BarausseSotiriouVega2016}. However, we must stress that (i) this is not true for all the cases studied here; (ii) unlike the spherical case, in cylindrical symmetry there is no event horizon, in the context of GR theory. Thus, the EA theory with a radial component of the aether vector field may be responsible for the emergence of universal horizons, even when this is not predicted in GR theory. Therefore, we can have black holes with cylindrical symmetry. This is a new result in the EA theory.

\clearpage

\section{{\bf Case 2:} ${\bf c_2 = 0}$, ${\bf c_{13} \ne 0}$, ${\bf c_{14} \ne 0}$ (${\bf c_2 \ne -c_{13}}$, ${\bf c_{14} \ne 0}$)}

Solving simultaneously the field equations (\ref{G11})-(\ref{G44}) already assuming that $c_2=0$
we obtain only one possible metric solution (included in Case 1), given by (\ref{solgeral}) with $\Sigma_1=\Sigma(c_2=0)$, and with two different aether vectors. Using the transformation (\ref{R}) we can obtain
\bqn
a_1&=&\frac{\epsilon   }{\sqrt{C_2 c_{13} }}R^{2 \Sigma_1 (1+(c_{14}-2) \Sigma_1)},{\rm \,(not\,in\,Case\, 1)}\\
b_1&=&  \sqrt{\frac{(1+c_{13}) }{c_{13}}} 2^{4\Sigma_1} \left( {\frac {R}{\Sigma_1}} \right) ^{-2\,\Sigma_1},\\
a_2&=&{\frac {\epsilon \sqrt {-C_2  c_{13} }}{\sqrt {  \left( c_{13}-c_{14} \right)  }}}R^{2 \Sigma_1 
	\left( 1+ \left( c_{14}-2 \right) \Sigma_1 \right) },{\rm \,(in\,Case 1: a_3)}\\
b_2&=&\sqrt {{-\frac {  c_{14} }
		{\left( c_{13}-c_{14} \right)}}}2^{4\Sigma_1}\left( {\frac {R}{\Sigma_1}} \right) ^{-2\,\Sigma_1},\\
a_3&=&{\frac {\epsilon}{\sqrt {-C_2 c_{13}}}}R ^{-4\,\Sigma_1 \left( -2\,\Sigma_1+1+c_{14}\,\Sigma_1 \right) },{\rm \,(in\,Case 1: a_1)}\\
b_3&=&   \sqrt {  \left( -1+c_{13} \right) {c_{13}}^{-1}}2^{4\Sigma_1}\left( {\frac {R}{\Sigma_1}} \right) ^{-2\,\Sigma_1},\\
a_4&=&\epsilon \sqrt {\frac {  c_{13} \left( c_{14}-2 \right) } {C_2 \left( {c_{13}}^{2}c_{14}+2 c_{13}-2 c_{14} \right) }}R ^{2 \left( 1+ \left( c_{14}-2 \right) \Sigma_1 \right) \Sigma_1},{\rm \,(not\,in\,Case\, 1)}\\
b_4&=&  \sqrt {{\frac {c_{14}\left( {c_{13}}^{2}+c_{13}-2 \right) }{{c_{13}}^{2}c_{14}+2 c_{13}-2 c_{14}}}}{2}^{4\Sigma_1}\left( {\frac {R}{\Sigma_1}} \right) ^{-2\,\Sigma_1}.
\eqn
Let us determine the Killing and universal horizons by finding the largest root of
\bq
{\chi}^{\alpha} {\chi}_{\alpha} = - A= -2^{-8\Sigma_1} \Sigma_1^{-4\Sigma_1} R^{4 \Sigma_1}=0,
\lb{r_{kh2}}
\eq
and 
\bqn
{\chi}^{\alpha} {u}_{\alpha} &=& A\, b_1= \sqrt {{\frac { \left( 1+c_{13}   \right) }{c_{13}} }}{2}^{-4\Sigma_1}\left( {\frac { R}{{\Sigma_1}}} \right) ^{2\Sigma_1}=0,\\
&=& A\, b_2=\sqrt {-{\frac {c_{14}}{-c_{14}+c_{13}}}}{2}^{-4\Sigma_1}\left( {\frac {R}{\Sigma_1}} \right) ^{2 \Sigma_1}=0,\\
&=& A\, b_3=\sqrt {{\frac { \left( -1+c_{13} \right) }{c_{13}} }}{2}^{-4\Sigma_1}\left( {\frac {R}{\Sigma_1}} \right) ^{2\,\Sigma_1}=0,\\
&=& A\, b_4=\sqrt {{\frac {c_{14}\, \left( {c_{13}}^{2}+c_{13}-2 \right) }{{c_{13}}^{2}c_{14}+2\,c_{13}-2\,c_{14}} }}{2}^{-4\Sigma_1}\left( {\frac {R}{\Sigma_1}} \right) ^{2\,\Sigma_1}=0.\\
\lb{r_{uh2}}
\eqn

Thus, the horizons are
\bqn
r_{kh}=r_{uh}=-\frac{C_4}{C_3}.
\eqn

The Kretschmann scalar is the same as that of the metric (\ref{solgeral})
with $\Sigma_1=\Sigma(c_2=0)$.

\section{{\bf Case 3:} ${\bf c_2 \ne 0}$, ${\bf c_{13} = 0}$, ${\bf c_{14} \ne 0}$ (${\bf c_2 \ne -c_{13}}$, ${\bf c_{14} \ne 0}$)}

Solving simultaneously the field equations (\ref{G11})-(\ref{G44}) assuming that $c_{13}=0$
we obtain only one possible metric solution, given by (\ref{solgeral}) with $\Sigma_2=\Sigma(c_{13}=0)$, and
with three different aether vectors.
Using again the transformation (\ref{R}) we have
\bqn
a_1 &=&\frac{\sqrt {2}}{2} \frac {\epsilon \sqrt { C_2  c_2 c_{14}  \left( c_2+c_{14}\right) }}{ C_2 c_2 c_{14}} R ^{2  \left( 1+\left( -2+c_{14} \right) \Sigma_2 \right) \Sigma_2},{\rm \,(not\,in\,Case\, 1)}\\
b_1 &=& \frac{\sqrt {2}}{2}  \sqrt {{\frac { 
			\left( 2 c_2 c_{14}+c_{14}+c_2 \right) }{c_2 c_{14}} }} 2^{4\Sigma_2} \left( \frac{   R  }{  \Sigma_2}  \right) ^{-2 \Sigma_2},\\
a_2&=&\frac{\sqrt {2}}{2} \frac {\epsilon \sqrt {-C_2\left( c_{14}-c_2+2 c_2 c_{14} \right) c_2  \left( -2+c_{14} \right)    
}} { C_2  \left( c_{14}-c_2+2 c_2 c_{14} \right)} R ^{2 \Sigma_2  \left( -2 \Sigma_2+1+c_{14} 
	\Sigma_2 \right) },{\rm \,(not\,in\,Case\, 1)}\nb\\
b_2&=&\frac{\sqrt {2}}{2} \sqrt {c_{14}  \left( 2+3 c_2 \right)  \left( c_{14}-c_2+2 c_2 c_{14} \right) ^{-1}}2^{4\Sigma_2} \left( {\frac { R }{\Sigma_2}} \right) ^{-2 \Sigma_2},\\
a_3&=&\frac {\epsilon \sqrt { C_2   \left( c_{14}-c_2 \right) c_2}}{ C_2  \left( c_{14}-c_2
	\right) }R^{2  \left( 1+ \left( -2+c_{14} \right) 
	\Sigma_2 \right) \Sigma_2},{\rm \,(not\,in\,Case\, 1)}\\
b_3&=&\sqrt {{\frac {c_{14}}{c_{14}-c_2} }}2^{4\Sigma_2} \left( {\frac {  R }{\Sigma_2}} \right) ^{-2 \Sigma_2}.
\eqn
Let us determine the Killing and universal horizons by finding the largest root of
\bq
{\chi}^{\alpha} {\chi}_{\alpha} =-A=-2^{-8\Sigma_2} \Sigma_2^{-4\Sigma_2} R^{4 \Sigma_2}=0,
\lb{r_{kh3}}
\eq
and
\bqn
{\chi}^{\alpha} {u}_{\alpha} &=& A b_1= \sqrt {-{\frac {(2c_{14} c_2+c_{14}+c_2)}{c_{14} c_{2}}}}{2}^{-4\Sigma_2}\left( {\frac {R}{\Sigma_2}} \right) ^{2 \Sigma_2}=0,\\
&=& A\, b_2 =\frac{1}{2} \sqrt {2}\sqrt {{\frac {c_{14}  \left( 3 c_{2}+2 \right) }{2 c_{14} c_{2}+c_{14}-c_{2}}}} {2}^{-4\Sigma_2}\left( {\frac {R}{\Sigma_2}} \right) ^{2 \Sigma_2}=0,\\
&=& A\, b_3 =\sqrt {{\frac {c_{14}}{c_{14}-c_{2}}}}{2}^{-4\Sigma_2} \left( {\frac {R}{\Sigma_2}} \right) ^{2 \Sigma_2}=0,
\lb{r_{uh3}}
\eqn

Thus, the horizons are
\bqn
r_{kh}=r_{uh}=-\frac{C_4}{C_3}.
\eqn

The Kretschmann scalar is the same as that of the metric (\ref{solgeral})
with $\Sigma_2=\Sigma(c_{13}=0)$.

\section{{\bf Case 4:} ${\bf c_2 \ne 0}$, ${\bf c_{13} \ne 0}$, ${\bf c_{14} = 0}$}

Solving simultaneously the field equations (\ref{G11})-(\ref{G44}) assuming that $c_{14}=0$
we obtain three possible metric solutions, thus

\subsection{Solution 1}

\bqn
A&=&{\frac {512 \sqrt [7]{2}\,\, {7}^{\frac{5}{7}} R ^{-\frac{2}{7}}}{343  R ^{2}}},\\
B&=&{\frac {7 C_2 \sqrt [7]{2}\,\, {7}^{\frac{5}{7}}}{128} \left\{ {\frac {R ^{-\frac{2}{7}}}{ R ^{2}}} \right\} ^{-\frac{3}{4}}},\\
C&=&\frac{1}{8} {C_1 {2}^{\frac{5}{7}}\,\,{7}^{\frac{4}{7}}{\frac {1}{\sqrt [4]{{\frac {R ^{-\frac{2}{7}}}{ R ^{2}}}}}}},\\
a&=&{\frac {8  \epsilon  {2}^{\frac{3}{7}} \sqrt [7]{7}}{7}{\frac {1}{\sqrt {-{C_2 c_{13} \left\{ {\frac { R ^{-\frac{2}{7}}}{ R ^{2}}} \right\} ^{-\frac{3}{4}}}}}}},\\
b&=&{\frac {7\,\,  {2}^{\frac{3}{7}} \sqrt [7]{7} R ^{2}}{32  R ^{-\frac{2}{7}}}\sqrt {{\frac { R ^{-\frac{2}{7}} \left( -1 +c_{13}\right) }{ R ^{2}c_{13}}}}},
\eqn
the Kretschmann scalar is given by
	\bqn
	K&=&{\frac {1087111168\,{2}^{5/7}{7}^{4/7}{C_3}^{4}}{5764801\,{C_2}^{2}}{R}^{-{\frac{52}{7}}}},\\
	\eqn
	assuming that $C_1=1$, $C_2=1$, $C_3=1$, $C_4=0$ then
	\bqn
	K&=&{\frac {1087111168\,{2}^{5/7}{7}^{4/7}}{5764801}{r}^{-{\frac{52}{7}}}}.
	\eqn
Let us determine the Killing and universal horizons by finding the largest root of
\bq
{\chi}^{\alpha} {\chi}_{\alpha} = - A= -{\frac {512 \sqrt [7]{2}\,\, {7}^{\frac{5}{7}} R ^{-\frac{2}{7}}}{343  R ^{2}}}=0,
\eq
and
\bqn
{\chi}^{\alpha} {u}_{\alpha} &=& A b_1= -{\frac {16\,\, {2}^{4/7}\,\,{7}^{6/7}}{49}\sqrt {{\frac {   R ^{2/7} \left( -1+c_{13} \right) }{ R ^{2}c_{13}}}}}=0,
\eqn
Thus, there are no horizons in this spacetime, nor any Killing or universal horizons.

\subsection{Solution 2}

\bqn
A&=&\frac{1}{4}  R ^{2},\\
B&=&C_2,\\
C&=&C_1,\\
a&=&2 {\frac {\epsilon \sqrt {- R ^{2}C_3 C_5}}{ R ^{2}C_3}},\\
b&=&2 {\frac {\sqrt {{C_3}^{2}{r}^{2}-4  C_5+2 C_3 rC_4+{C_4}^{2}}}{ R ^{2}}},\\
K&=&0.
\eqn

Using Maple 16 and GRTensorII, we can calculate the 18 scalar polynomial invariants of the Riemann tensor \cite{Carminati1991}\cite{Zakhary1997}. They are: four real invariants from the Ricci tensor; four complex invariants from the Weyl tensor; eight complex and two real invariants from combinations of Ricci and Weyl, for this solution. However, all the invariants are zero.

Let us determine the Killing and universal horizons by finding the largest root of
\bq
{\chi}^{\alpha} {\chi}_{\alpha} =-A=\frac{1}{4}  R ^{2}=0,
\lb{r_{kh4}}
\eq
and
\bqn
{\chi}^{\alpha} {u}_{\alpha} &=& A\, b= \frac{1}{2} \sqrt {{C_3}^{2}{r}^{2}+2 C_3 C_4 r+{C_4}^{2}-4 C_5}=0,
\lb{r_{uh4}}
\eqn
Thus, the horizons are
\bqn
r_{kh}&=&-\frac{C_4}{C_3},\\
r_{uh}&=&{\frac {-C_4 + 2 \epsilon  \sqrt {C_5}}{C_3}}.
\eqn

\subsection{Solution 3}

\bqn
A&=&4  R ^{-2},\\
B&=&4 {\frac {C_2}{ R ^{2}}},\\
C&=&4 {\frac {C_1}{ R ^{2}}},\\
a&=&\frac{1}{2} {\epsilon \sqrt {2}{\frac {1}{\sqrt {{\frac {C_2 \left( c_{13}+3 c_{2} \right) }{ R ^{2}}}}}}},\\          
b&=&\frac{1}{2} \sqrt {{\frac {c_{13}+3 c_{2}+2}{ R ^{2} \left( c_{13}+3 c_{2} \right) }}}R ^{2},
\eqn
then the Kretschmann scalar is given by
\bqn
K&=&\frac{3}{2}{\frac {{C_3}^{4}}{{C_2}^{2}}}.
\eqn

Using the same calculus of the invariants mentioned above, we can show the unique non-null 
invariant is the Ricci scalar $-3C_3^2/C_2$.

Let us determine the Killing and universal horizons by finding the largest root of
\bq
{\chi}^{\alpha} {\chi}_{\alpha} = - A= -R ^{-2}=0,
\eq
and
\bqn
{\chi}^{\alpha} {u}_{\alpha} &=& A\, b_1= 2 \sqrt {{\frac {c_{13}+3 c_2+2}{ R ^{2} \left( c_{13}+3 c_2 \right) }}}=0,
\eqn
Thus, there are no horizons in this spacetime, neither Killing nor universal horizons.

\section{{\bf Case 5:} ${\bf c_2 = 0}$, ${\bf c_{13} = 0}$, ${\bf c_{14} = 1}$}

Solving simultaneously the field equations (\ref{G11})-(\ref{G44}) assuming that $c_2=c_{13}=0$ and $c_{14}=1$ because for a general $c_{14}$ the system is unsolvable.  Thus, we obtain three solutions, one of which gives $b(r)=0$, i.e., the aether vector has only the time component. Thus, the other two are given by: 

\subsection{Solution 1}

\bqn
A&=&4  R ^{-2},\\
B&=&\frac{1}{16} { {C_5}{ R ^{4}}},\\
C&=&\frac{1}{16} {C_1}{ R ^{4}},\\
a&=&{\frac {2\,\epsilon}{ R ^{2}C_5}\sqrt {- R ^{2}C_2\, \left( 4\, R ^{-2}-C_2\right) }},\\          
b&=&\frac{1}{4}\,\sqrt {C_2} R ^{2},
\eqn
then the Kretschmann scalar is given by
\bqn
K&=&49152 {\frac {{C_3}^{4}}{ R ^{12}{C_5}^{2}}}.
\eqn

Let us determine the Killing and universal horizons by finding the largest root of
\bq
{\chi}^{\alpha} {\chi}_{\alpha} = - A= -R ^{-2}=0,
\eq
and
\bqn
{\chi}^{\alpha} {u}_{\alpha} &=& A\, b= \sqrt {C_2}=0,
\eqn
Thus, there are no horizons in this spacetime, and it is neither a Killing nor a universal horizon.

\subsection{Solution 2}

\bqn
A&=&- R ^{-1},\\
B&=&{C_2 \left( - R ^{-1}\right) ^{-\frac{3}{2}}},\\
C&=&-C_1  R ^{3},\\
a&=&\frac {\epsilon}{C_2}\sqrt {{\frac {C_2  \left( 1+C_5  R  \right) }{R}{\frac {1}{\sqrt {- R ^{-1}}}}}}\sqrt {- R ^{-1}},\\          
b&=&-\sqrt {C_5} R,
\eqn
then the Kretschmann scalar is given by
\bqn
K&=&-{\frac {63}{4}} {\frac {{C_3}^{4}}{ R ^{7}{C_2}^{2}}}.
\eqn

Let us determine the Killing and universal horizons by finding the largest root of
\bq
{\chi}^{\alpha} {\chi}_{\alpha} = - A= R ^{-1}=0,
\eq
and
\bqn
{\chi}^{\alpha} {u}_{\alpha} &=& A\,b= \sqrt {C_5}=0,
\eqn
Thus, there are no horizons in this spacetime, nor any Killing or universal ones.

\section{Conclusions}

In this work, we present several exact solutions for a static, cylindrically symmetric vacuum spacetime in the EA theory, where the aether vector has both time and radial components. We have shown two surprising results: the existence of black holes and universal horizons in cylindrical symmetry. Unlike in spherical symmetry, cylindrical symmetry has no event horizon in GR. This is a new result in the Einstein-Aether (EA) theory. We also found several new solutions whose metric is similar to that in our previous paper, but with two, three, or four different aether vectors. In the static EA case, $\sigma$ represents the linear energy density, while $\Sigma$ in this paper is a combination of the aether parameters, i.e., $\Sigma=\Sigma(c_2,c_{13},c_{14})$. Thus, the energy density of the cylinder in the dynamical EA case depends on the aether parameters. Several of the metric solutions obtained are the generalizations in EA theory of the Levi-Civita (LC) spacetime in GR theory. For the Case 1, where ${c_2 \ne -c_{13}}$, ${c_{14} \ne 0}$ we have noticed that, depending on the choice of $\Sigma$ and $c_{14}$, the spacetime can be not singular at the axis $r=0$. More specifically, depending on the choice of $\Sigma$ and $c_{14}$ in the range $\Sigma>\frac{1}{2}$ and $c_{14}>3/2$, or $\Sigma<1/2$ and $c_{14}>2$ the spacetime can be not singular at $r=0$. However, if $\Sigma>1/2$ (in this case the solution no longer preserves cylindrical symmetry) and if $c_{14}>2$, we will have a negative gravitational coupling constant, meaning repulsive gravity.  Then, the result seems completely different from that obtained in GR, where the axis $r=0$ is always singular for all values of $\Sigma$ different from $0$, $1/2$, and $\infty$. Since the exponent $f$ is always negative when $c_{14}=0$, this is not true if we restrict $\Sigma$ and $c_{14}$ to the appropriate ranges.

\section {Acknowledgments}

The financial assistance from FAPERJ/UERJ (MFAdaS) is gratefully acknowledged. The author (RC) acknowledges financial support from FAPERJ (no. E-26/171.754/2000, E-26/171.533/2002, and E-26/170.951/2006).  The author (MFAdaS) also acknowledges financial support from Financiadora de Estudos e Projetos (FINEP), Brazil (Ref. 2399/03).

\appendix
\setcounter{section}{1}
\section*{Appendix A}

The field equations (\ref{G11})-(\ref{G44}) rewritten collecting the terms in terms of 
$c_{123}$, $c_{14}$ and $c_2$ instead of $c_{13}$, $c_{14}$ and $c_2$. We can notice
that the factors of $c_{2}$ are not the same in both cases, meaning that the corresponding
spherical solutions \cite{Zhang2020} \cite{Chan2022} are not the same in this work. Thus,
\bqn
G_{11}&=&\frac{1}{8{ A^{2} \left(  a^2 B + 1 \right)  C^{2}B }} \times\nb\\
&&\left\{  \left[ -2  C^{2} \left(  a^2 B + 1 \right)  A^{2} a^{2} B'^{2}-\right.\right.\nb\\
&&\left.\left. 4 A C \left( \frac{1}{2} C  a^{2}B  \left(  a^2 B + 1 \right) A' +
A C B  \left(  a^2 B + 1 \right) a a'  \right) B' -\right.\right.\nb\\
&&\left.\left. \left(  C^{2} a^{2}B  \left(  a^2 B + 1 \right)  A'^{2}+
4 A  C^{2}B a  a'  \left(  a^2 B + 1 \right) A' + \right.\right.\right.\nb\\
&&\left.\left.\left. A^{2} \left( -4  C^{2} \left( - a^{2}B -1 \right)  a'^{2}+ C'^{2} a^{2} \left(  a^2 B + 1 \right)  \right) B  \right) B  \right] c_{123}+\right. \nb\\
&&\left. \left[  A^{2} C^{2} a^{4}B  B'^{2}-\right.\right.\nb\\
&&\left.\left. 4 A C  \left( -\frac{1}{2} C  a^{2}B  \left(  a^2 B + 1 \right) A' -A C  B^{2} a^{3}a'  \right) B' -\right.\right.\nb\\
&&\left.\left. \left( - C^{2} \left(  a^2 B + 1 \right)^{2} A'^{2}-4 A  C^{2}B a  a'  \left(  a^2 B + 1 \right) A' -\right.\right.\right.\nb\\
&&\left.\left.\left. 4  A^{2} C^{2} a^{2} B^{2} a'^{2} \right) B  \right] c_{14}+\right. \nb\\
&&\left.  \left[ -2  C^{2} \left(  a^2 B + 1 \right)  A^{2} a^{2} B'^{2}-\right.\right.\nb\\
&&\left.\left. 4 A C  \left( \frac{1}{2} C  a^{2}B  \left(  a^2 B + 1 \right) A' +A  \left( C B  \left(  a^2 B + 1 \right) a a' + \right.\right.\right.\right.\nb\\
&&\left.\left.\left.\left. C'  a^{2}B  \left(  a^2 B + 1 \right)  \right)  \right) B' - \left( 2 A C  C'  a^{2}B  \left(  a^2 B + 1 \right) A' +\right.\right.\right.\nb\\
&&\left.\left.\left. 4  A^{2} C' C a  \left(  a^2 B + 1 \right)  a' B  \right) B  \right] c_{2}+\right. \nb\\
&&\left. -4 A C  \left[ -\frac{1}{2} C  \left(  a^2 B + 1 \right) A' -\frac{1}{2} A  C'  \left(  a^2 B + 1 \right)  \right] B' +\right. \nb\\
&&\left. 2 C A B  C'  A'  \left(  a^2 B + 1 \right) \right\},\\
G_{41}&=&  \frac{1}{4{A  \left(  a ^{2}B +1 \right) \sqrt {A  \left(  a ^{2}B +1 \right) } B ^{2} C ^{2}}} \times \nb\\
&&\left\{  \left[ -2 A  B^{2} C^{2}a  \left(  a^{2}B +1 \right)^{2}A'' -2  \left(  a^{2}B +1 \right)^{2} C^{2}a B  A^{2}B'' +\right.\right.\nb\\
&&\left.\left. 4  \left(  a^{2}B +1 \right)  C^{2} \left( - a^{2}B -1 \right)  B^{2} A^{2}a'' + A^{2} B^{2}a  \left(  a^{2}B +1 \right)^{2} C'^{2}+ \right.\right.\nb\\
&&\left.\left. \left(  a^{2}B +1 \right) C B  \left( 2  \left( - a^{2}B -1 \right) B A a' + \left(  \left( - a^{2}B -1 \right) A B' -\right.\right.\right.\right.\nb\\
&&\left.\left.\left.\left. B  A'  \left(  a^{2}B +1 \right)  \right) a  \right) A C' +2  \left( 2 B  \left(  \left( - a^{4} B^{2}-2  a^{2}B -1 \right) A B' +\right.\right.\right.\right.\nb\\
&&\left.\left.\left.\left. \frac{1}{2}  A'  \left(  a^{2}B +1 \right)  \left( - a^{2}B -1 \right) B  \right) A a' + \right.\right.\right.\nb\\
&&\left.\left.\left. \left(  \left(  a^{4} B^{2}+2  a^{2}B +1 \right)  A^{2} B'^{2}+\frac{1}{2}  A'  \left(  a^{2}B +1 \right)  \left( - a^{2}B -1 \right) B A B' + \right.\right.\right.\right.\nb\\
&&\left.\left.\left.\left. B^{2} A'^{2} \left(  a^{2}B +1 \right)^{2} \right) a  \right)  C^{2} \right] c_{123} + \right.\nb\\
&&\left. \left( 2 A  B ^{2} C ^{2}a \left(  a ^{2}B +1 \right)^{2} A'' +2  \left(  a ^{2}B +1 \right)  C ^{2} a ^{3} B ^{2} A ^{2} B'' +\right.\right.\nb\\
&&\left.\left. 4  \left(  a ^{2}B +1 \right)  C ^{2} a ^{2} B ^{3} A ^{2} a'' +\right.\right. \nb\\
&&\left.\left. \left(  a ^{2}B +1 \right) C B  \left( 2  a ^{2} B ^{2}A  a' + \left(  a ^{2}B A  B' +B  A'  \left(  a ^{2}B +1 \right)  \right) a  \right) A  C' +\right.\right. \nb\\
&&\left.\left. 2  \left( 2  a'^{2} A ^{2} B ^{3}a +\right.\right.\right.\nb\\
&&\left.\left.\left. 2 B  \left(  \left(  a ^{4} B ^{2}+2  a ^{2}B  \right) A  B' + 
\frac{1}{2}  A'  \left(  a ^{2}B +1 \right)  a ^{2} B ^{2} \right) A  a' +\right.\right.\right.\nb\\
&&\left.\left.\left.  \left( - \frac{1}{2}  a ^{4} B ^{2} A ^{2} B'^{2}+ \frac{1}{2}  A'  \left(  a ^{2}B +1 \right)  a ^{2} B ^{2}A  B' -\right.\right.\right.\right. \nb\\
&&\left.\left.\left.\left. B ^{2} A'^{2} \left(  a ^{2}B +1 \right)^{2} \right) a  \right)  C ^{2} \right) c_{14}+\right. \nb\\
&&\left. \left( -2  \left(  a ^{2}B +1 \right)^{2} C ^{2}a B  A ^{2} B'' -2  A ^{2} B ^{2}C a  \left(  a ^{2}B +1 \right) ^{2} C'' + \right.\right.\nb\\
&&\left.\left. A ^{2} B ^{2}a  \left(  a ^{2}B +1 \right) ^{2} C'^{2}+ \left(  a ^{2}B +1 \right) C B  \left( A  \left(  a ^{2}B +1 \right)  B' +  \right.\right.\right.\nb\\
&&\left.\left.\left. B  A'  \left(  a ^{2}B +1 \right)  \right) a A  C' +2  \left(  \left(  a ^{4} B ^{2}+2  a ^{2}B +1 \right)  A ^{2} B'^{2}+ \right.\right.\right.\nb\\
&&\left.\left.\left. \frac{1}{2}  A'  \left(  a ^{2}B +1 \right) ^{2}B A  B'  \right) a  C ^{2} \right) c_{2} \right\},\\
G_{22}&=&\frac{1}{8{ A ^{2} \left(  a ^{2}B +1 \right)  B ^{3}C }}  \times\nb\\
&&\left\{ \left[ -4 C  A ^{2} \left(  a ^{2}B +1 \right)  C''  a ^{2} B ^{3}+ \left(  a ^{2}B +1 \right)  C^{2} B ^{3} a ^{2} A'^{2}-\right.\right. \nb\\
&&\left.\left. 6  \left(  a ^{2}B +1 \right) C  \left( -\frac{1}{3} C a  B' +\frac{1}{3}  \left( -2 C  a' + C' a  \right) B  \right) a  B ^{2}A  A' +\right.\right.\nb\\
&&\left.\left. 2  \left(  C ^{2} \left(  a ^{4} B ^{2}+ a ^{2}B  \right)  B'^{2}-2 C  \left( 5  \left( -\frac{1}{5}  a ^{2}B -\frac{1}{5} \right) C  a' +\right.\right.\right.\right. \nb\\
&&\left.\left.\left.\left.  C' a  \left(  a ^{2}B +1 \right)  \right) a  B ^{2} B' +\frac{3}{2}  B ^{3} \left( -\frac{8}{3}  C ^{2} \left( - \frac{1}{2}  a ^{2}B - \frac{1}{2} \right)  a'^{2}-\right.\right.\right.\right.\nb\\
&&\left.\left.\left. \frac{8}{3}  C' C a  \left(  a ^{2}B +1 \right)  a' + C'^{2} a ^{2} \left(  a ^{2}B +1 \right)  \right)  \right)  A ^{2} \right] c_{123}+ \nb\\
&&\left.\left. \left[ 2  \left(  a ^{2}B +1 \right)  C ^{2} B ^{2} \left( - \frac{1}{2}  a ^{2}B - \frac{1}{2} \right)  A'^{2}-\right.\right.\right. \nb\\
&&\left.\left.\left.\left. 6  \left(  a ^{2}B +1 \right) C  \left( \frac{1}{3} C a  B' +\frac{2}{3} C  a' B  \right) a  B ^{2}A  A' +\right.\right.\right.\right.\nb\\
&&\left.\left.\left. 2  \left( - \frac{1}{2}  C ^{2} a ^{4} B ^{2} B'^{2}-2  C ^{2} a ^{3} B ^{3} a'  B' -2  B ^{4} C ^{2} a ^{2} a'^{2} \right)  A ^{2} \right) c_{14}+ \right.\right.\nb\\
&&\left. \left( -4 A  B ^{3} C ^{2} \left(  a ^{2}B +1 \right)  a ^{2} A'' -8  \left(  a ^{2}B +1 \right)  C ^{2} B ^{2} a ^{2} A ^{2} B'' -\right.\right. \nb\\
&&\left.\left. 8 a  C ^{2} A ^{2} B ^{3} a''  \left(  a ^{2}B +1 \right) +2  \left(  a ^{2}B +1 \right)  C ^{2} B ^{3} a ^{2} A'^{2}-\right.\right.\nb\\
&&\left.\left. 6  \left(  a ^{2}B +1 \right) C  \left( C a  B' +2 C  a' B  \right) a  B ^{2}A  A' +\right.\right.\nb\\
&&\left.\left. 2  \left(  C ^{2} \left(  a ^{4} B ^{2}+ a ^{2}B  \right)  B'^{2}-10  \left(  a ^{2}B +1 \right)  C ^{2} a' a  B ^{2} B' -\right.\right.\right.\nb\\
&&\left.\left.\left. 4  B ^{3} C ^{2} \left(  a ^{2}B +1 \right)  a'^{2} \right)  A ^{2} \right] c_{2}+\right.\nb\\
&&\left. 4  C ^{2} A''  B ^{2}A  \left(  a ^{2}B +1 \right) +4  C ^{2} B'' B  A ^{2} \left(  a ^{2}B +1 \right) -\right.\nb\\
&&\left. 2  B ^{2} A'^{2} C ^{2} \left(  a ^{2}B +1 \right) +2  C ^{2} \left( -2  a ^{2}B -2 \right)  B'^{2} A ^{2} \right\},\\
G_{33}&=& \frac{1}{8{ A ^{2} \left(  a ^{2}B +1 \right)  C ^{2}B }} \times\nb\\
&&\left\{ \left[ -4  A ^{2}B  C ^{2} a ^{2} \left(  a ^{2}B +1 \right)  B'' + \left(  a ^{2}B +1 \right)  C ^{2} a ^{2} B ^{2} A'^{2}+\right.\right. \nb\\
&&\left.\left. 4  \left(  a ^{2}B +1 \right)  C ^{2}a  B ^{2} a' A  A' +2  \left(  \left(  a ^{2}B +1 \right)  C ^{2} a ^{2} B'^{2}- \right.\right.\right. \nb\\
&&\left.\left.\left. \left(  \left(  a ^{2}B +1 \right)  C'  a ^{2}B +6 C  \left( \frac{1}{3}  a ^{2}B +\frac{1}{3} \right) a B  a'  \right) C  B' +\right.\right.\right. \nb\\
&&\left.\left.\left. \left(  \frac{1}{2}  \left(  a ^{2}B +1 \right)  a ^{2}B  C'^{2}-4  C ^{2} \left( - \frac{1}{2}  a ^{2}B - \frac{1}{2} \right) B  a'^{2} \right) B  \right)  A ^{2} \right] c_{123} +\right.\nb\\
&&\left. \left[ 2  \left(  a ^{2}B +1 \right)  C ^{2} \left( - \frac{1}{2}  a ^{2}B - \frac{1}{2} \right) B  A'^{2}-\right.\right.\nb\\
&&\left.\left. 4  \left(  a ^{2}B +1 \right) C  \left(  \frac{1}{2} C  B'  a ^{2}B +C a  B ^{2} a'  \right) A  A' +\right.\right.\nb\\
&&\left.\left. 2  \left( - \frac{1}{2}  C ^{2} a ^{4}B  B'^{2}-2  C ^{2} a ^{3} B ^{2} a'  B' -2  C ^{2} a ^{2} B ^{3} a'^{2} \right)  A ^{2} \right] c_{14}+ \right.\nb\\
&&\left. \left[ -4 A  C ^{2} B ^{2} \left(  a ^{2}B +1 \right)  a ^{2} A'' -4  A ^{2}B  C ^{2} a ^{2} \left(  a ^{2}B +1 \right)  B'' -\right.\right. \nb\\
&&\left.\left. 4  A ^{2} B ^{2}C  \left(  a ^{2}B +1 \right)  a ^{2} C'' -8 a  C ^{2} A ^{2} B ^{2} a''  \left(  a ^{2}B +1 \right) +\right.\right.\nb\\
&&\left.\left. 2  \left(  a ^{2}B +1 \right)  C ^{2} a ^{2} B ^{2} A'^{2}-\right.\right.\nb\\
&&\left.\left. 4  \left(  a ^{2}B +1 \right) C  \left( C  B'  a ^{2}B + \frac{1}{2}  \left( 6 C a B  a' + C'  a ^{2}B  \right) B  \right) A  A' +\right.\right.\nb\\
&&\left.\left. 2  \left(  \left(  a ^{2}B +1 \right)  C ^{2} a ^{2} B'^{2}- \right.\right.\right.\nb\\
&&\left.\left.\left. \left(  \left(  a ^{2}B +1 \right)  C'  a ^{2}B +6  \left(  a ^{2}B +1 \right) C a B  a'  \right) C  B' +\right.\right.\right.\nb\\
&&\left.\left.\left. \left(  \left(  a ^{2}B +1 \right)  a ^{2}B  C'^{2}-4  a' B C a  \left(  a ^{2}B +1 \right)  C' -\right.\right.\right.\right.\nb\\
&&\left.\left.\left.\left. 4  \left(  a ^{2}B +1 \right)  C ^{2}B  a'^{2} \right) B  \right)  A ^{2} \right] c_{2}+ \right.\nb\\
&&\left. 4  A''  C ^{2}B A  \left(  a ^{2}B +1 \right) +4  C'' C B  A ^{2} \left(  a ^{2}B +1 \right) -\right.\nb\\
&&\left. 2 B  A'^{2} C ^{2} \left(  a ^{2}B +1 \right) -4  \left(  a ^{2}B +1 \right) C  \left(  \frac{1}{2} C  B' - \frac{1}{2}  C' B  \right) A  A' +\right.\nb\\
&&\left. 2  \left( - \left(  a ^{2}B +1 \right)   C'  C  B' + \left( - a ^{2}B -1 \right)  C'^{2}B  \right)  A ^{2} \right\},\\
G_{44}&=&\frac{1}{8{A  \left(  a ^{2}B +1 \right)  B ^{3} C ^{2}}} \times\nb\\
&&\left\{ \left[ 4  \left(  a ^{2}B +1 \right)  C ^{2} B ^{2} a^{2} A ^{2} B'' +4 A  B ^{3} C ^{2} \left(  a ^{2}B +1 \right)  a^{2} A'' +\right.\right.\nb\\
&&\left.\left. 8 a  C ^{2} A ^{2} B ^{3} a''  \left(  a ^{2}B +1 \right) -2  C ^{2} \left(  a ^{4} B ^{2}+ a ^{2}B  \right)  A ^{2} B'^{2}+\right.\right.\nb\\
&&\left.\left. 2  \left( A a  \left(  a ^{2}B +1 \right)  C' +2 C  \left(  \left( 3  a ^{2}B +3 \right) A  a' +\right.\right.\right.\right.\nb\\
&&\left.\left.\left.\left. a  A'  \left(  a ^{2}B +1 \right)  \right)  \right) C a  B ^{2}A  B' \right.\right.\nb\\
&&\left.\left. -2  \left(  \frac{1}{2}  \left(  a ^{2}B +1 \right)  a ^{2}B  A ^{2} C'^{2}-\right.\right.\right.\nb\\
&&\left.\left.\left. 2  \left(  a ^{2}B +1 \right) C  \left( A B a  a' + \frac{1}{2}  A'  a ^{2}B  \right) A  C' +\right.\right.\right.\nb\\
&&\left.\left.\left. 2  C ^{2} \left(  \left( - a ^{2}B -1 \right) B  A ^{2} a'^{2}-2 A B a  A'  \left(  a ^{2}B +1 \right)  a' + \right.\right.\right.\right.\nb\\
&&\left.\left.\left.\left. \frac{3}{4}  A'^{2} \left(  a ^{2}B +1 \right)  a ^{2}B  \right)  \right)  B ^{2} \right] c_{123}+\right.\nb\\
&&\left. \left[ -4  \left(  a ^{2}B +1 \right)  C ^{2} B ^{2} a ^{2} A ^{2} B'' -4  \left(  a ^{2}B +1 \right) ^{2} C ^{2} B ^{2}A  A'' -\right.\right.\nb\\
&&\left.\left. 8 a  C ^{2} A ^{2} B ^{3} a''  \left(  a ^{2}B +1 \right) + C ^{2} a ^{4} B ^{2} A ^{2} B'^{2}+\right.\right.\nb\\
&&\left.\left. 2  \left( -A a  \left(  a ^{2}B +1 \right)  C' +2 C  \left(  \left( -3  a ^{2}B -4 \right) A  a' -\right.\right.\right.\right.\nb\\
&&\left.\left.\left.\left. a  A'  \left(  a ^{2}B +1 \right)  \right)  \right) C a  B ^{2}A  B' -\right.\right.\nb\\
&&\left.\left. 2  \left( -2  \left(  a ^{2}B +1 \right) C  \left( -A B a  a' - \frac{1}{2}  A'  \left(  a ^{2}B +1 \right)  \right) A  C' +\right.\right.\right.\nb\\
&&\left.\left.\left. 2  C ^{2} \left(  \left(  a ^{2}B +2 \right) B  A ^{2} a'^{2}+2 A B a  A'  \left(  a ^{2}B +1 \right)  a' - \right.\right.\right.\right.\nb\\
&&\left.\left.\left.\left. \frac{3}{4}  A'^{2} \left(  a ^{2}B +1 \right) ^{2} \right)  \right)  B ^{2} \right] c_{14}+\right.\nb\\
&&\left.  \left[ 4  \left(  a ^{2}B +1 \right)  C ^{2} B ^{2} a ^{2} A ^{2} B'' +4 C  A ^{2} \left(  a ^{2}B +1 \right)  C''   a ^{2} B ^{3}-\right.\right.\nb\\
&&\left.\left. 2  C ^{2} \left(  a ^{4} B ^{2}+ a ^{2}B  \right)  A ^{2} B'^{2}+2  \left( A a  \left(  a ^{2}B +1 \right)  C' +\right.\right.\right.\nb\\
&&\left.\left.\left. 2  \left(  a ^{2}B +1 \right) C A  a'  \right) C a  B ^{2}A  B' -2  \left(  \left(  a ^{2}B +1 \right)  a ^{2}B  A ^{2} C'^{2}-\right.\right.\right.\nb\\
&&\left.\left.\left. 2 B  C' C a  \left(  a ^{2}B +1 \right)  a'  A ^{2} \right)  B ^{2} \right] c_{2}+\right.\nb\\
&&\left. -4  C ^{2} B'' B  A ^{2} \left(  a ^{2}B +1 \right) -4  A ^{2}C  B ^{2} \left(  a ^{2}B +1 \right)  C'' -\right.\nb\\
&&\left. 2  C ^{2} \left( -2  a ^{2}B -2 \right)  B'^{2} A ^{2}-2  \left( - a ^{2}B -1 \right)  A ^{2} C'^{2}  B ^{2} \right\}.
\eqn

\section{References}

\end{document}